\documentclass[10pt,aps,pra,twocolumn,floatfix,nofootinbib,superscriptaddress,longbibliography]{revtex4-2}
\newcommand{\revtitle}[1]{#1}
\usepackage[utf8]{inputenc}

\usepackage[dvipsnames]{xcolor}
\usepackage{bm,graphicx,mathrsfs,amsmath,amssymb,mathtools,makecell,bbm,amsthm,dsfont,color,times,txfonts,nicefrac,framed,enumitem,tikz,physics,wrapfig,amsfonts,lipsum,nicematrix,xargs, multirow}
\usepackage{float}
\usepackage{todonotes}
\definecolor{equationcolor}{RGB}{222,94,100}
\definecolor{changescolor}{rgb}{0, 0, 0.7}
\newcommand{\rev}[1]{\textcolor{blue}{#1}}
\newcommand{\iden}{\mathbbm{1}}
\usepackage[colorlinks=true,linkcolor=changescolor,citecolor=equationcolor]{hyperref}
\hypersetup{urlcolor=equationcolor}
\usetikzlibrary{arrows.meta}
\usetikzlibrary{positioning}
\usetikzlibrary{calc} 
\usepackage{comment}
\graphicspath{ {Figures} }
\usepackage{transparent} % Fixes the "\transparent" error
\usepackage{import}

\usepackage{tikz}
\usepackage{xcolor}
\usepackage{quantikz}  % Standard package for quantum circuits

\usepackage{ragged2e}

\usetikzlibrary{shapes.geometric, positioning, arrows.meta, calc}

\definecolor{daggreen}{HTML}{3A9B7A}
\definecolor{dagblue}{HTML}{4A90E2}
\definecolor{dagorange}{HTML}{E67E22}
\definecolor{dagpurple}{HTML}{8E44AD}
\definecolor{daggray}{HTML}{7F8C8D}
\definecolor{eveline}{HTML}{D32F2F}

\renewcommand{\d}{\textrm{d}}

\usepackage[T1]{fontenc}
\IfFileExists{lmodern.sty}{\usepackage{lmodern}}{\usepackage{mathptmx}}
\usepackage{amsmath,amssymb,graphicx,microtype,titlesec,subcaption,balance,placeins}
\usetikzlibrary{arrows.meta,shapes.geometric,positioning,calc}

\renewcommand{\thesection}{\Roman{section}}
\renewcommand{\thesubsection}{\Alph{subsection}}
\renewcommand{\thesubsubsection}{\arabic{subsubsection}}
\titleformat{\section}{\centering\normalfont\bfseries\small}{\thesection.}{0.5em}{}
\titleformat{\subsection}{\centering\normalfont\bfseries\small}{\thesubsection.}{0.5em}{}
\titleformat{\subsubsection}{\normalfont\itshape\small}{\thesubsubsection.}{0.5em}{}

\renewcommand{\tr}{\operatorname{Tr}}

\definecolor{cA}{RGB}{31,111,178}
\definecolor{cB}{RGB}{110,110,110}
\definecolor{cC}{RGB}{226,121,26}
\definecolor{cE}{RGB}{178,24,43}
\definecolor{cS}{RGB}{94,60,153}
\definecolor{cX}{RGB}{46,125,50}

\tikzset{
 party/.style={circle,draw=cA!80!black,fill=cA!10,minimum size=6.5mm,inner sep=0pt,font=\small},
 eve/.style={circle,draw=cE,fill=cE!12,minimum size=6.5mm,inner sep=0pt,font=\small},
 source/.style={regular polygon,regular polygon sides=3,draw=cS,fill=cS!12,minimum size=8.5mm,inner sep=0pt,font=\small},
 latent/.style={regular polygon,regular polygon sides=3,draw=cE,fill=cE!8,minimum size=8.5mm,inner sep=0pt,font=\small},
 setting/.style={rectangle,draw=cX,fill=cX!10,minimum size=5mm,inner sep=1pt,font=\small},
 arr/.style={-{Stealth[length=1.6mm]},semithick},
 earr/.style={-{Stealth[length=1.6mm]},semithick,cE},
}

\newcommand{\gbox}[6]{%
 \draw[rounded corners=2pt,draw=#6,fill=#6!13,thick]
 ({#1-#4/2},{#2+0.27}) rectangle ({#1+#4/2},{#3-0.27});
 \node[text=#6!85!black,font=\small] at (#1,{(#2+#3)/2}) {#5};}
\newcommand{\meas}[2]{%
 \draw[fill=white,rounded corners=1pt] ({#1-0.22},{#2-0.19}) rectangle ({#1+0.22},{#2+0.19});
 \draw ({#1-0.15},{#2-0.09}) arc[start angle=160,end angle=20,radius=0.16];
 \draw[-{Stealth[length=0.9mm]}] (#1,{#2-0.11})--({#1+0.12},{#2+0.13});}
\newcommand{\sep}[3]{\draw[gray!60,densely dotted] (#1,#2)--(#1,#3);}

\newcommand{\smallgate}[4]{\node[draw=#4,fill=#4!10,rounded corners=1pt,minimum width=8mm,minimum height=4.4mm,inner sep=1pt,font=\small] at (#1,#2) {#3};}

\AtBeginDocument{%
  \titleformat{\subsubsection}[block]
    {\normalfont\small\itshape\filcenter}
    {\thesubsubsection.}
    {0.5em}
    {}

  \titlespacing*{\subsubsection}
    {0pt}
    {2ex plus 1ex minus .2ex}
    {1ex plus .2ex}
}

\begin{document}

\title{Variational Certification of Randomness in Quantum Networks}
\author{Diogo Duarte}
\affiliation{Physics Department, Federal University of Rio Grande do Norte, Natal, 59072-970, Rio Grande do Norte, Brazil}
\affiliation{International Institute of Physics, Federal University of Rio Grande do Norte, 59078-970, Natal, Brazil}
\author{Alberto Palhares}
\affiliation{Physics Department, Federal University of Rio Grande do Norte, Natal, 59072-970, Rio Grande do Norte, Brazil}
\affiliation{International Institute of Physics, Federal University of Rio Grande do Norte, 59078-970, Natal, Brazil}
\author{Tailan S. Sarubi}
\affiliation{Physics Department, Federal University of Rio Grande do Norte, Natal, 59072-970, Rio Grande do Norte, Brazil}
\affiliation{International Institute of Physics, Federal University of Rio Grande do Norte, 59078-970, Natal, Brazil}
\author{Jonatan Bohr Brask}
	\affiliation{Center for Macroscopic Quantum States bigQ, Department of Physics,
Technical University of Denmark, Fysikvej 307, 2800 Kgs. Lyngby, Denmark}
\author{João Medeiros de Araújo}
\affiliation{Physics Department, Federal University of Rio Grande do Norte, Natal, 59072-970, Rio Grande do Norte, Brazil}
\author{Rafael Chaves }
\affiliation{International Institute of Physics, Federal University of Rio Grande do Norte, 59078-970, Natal, Brazil}

\begin{abstract}
Certifying randomness requires determining how well an eavesdropper can guess the outcomes while remaining compatible with the observed correlations. Semidefinite-programming hierarchies provide powerful tools for bounding the eavesdropper’s optimal guessing probability, particularly in standard Bell scenarios. However, quantum networks pose a fundamental difficulty since their correlations are subject to non-convex constraints, most notably those arising from the independence of distinct sources, which standard SDP relaxations cannot, in general, faithfully reproduce.  Here, we introduce a complementary variational approach in which quantum states, measurements, and adversarial operations are parametrized by variational quantum circuits designed to satisfy the relevant physical and causal constraints by construction. Each optimized circuit provides an explicit adversarial strategy, yielding an achievable lower bound on Eve’s optimal guessing probability. We benchmark this approach in standard Bell scenarios and dimension-bounded prepare-and-measure protocols, and apply it to bilocal and triangle networks under different adversarial models. Our results establish variational optimization as a constructive complement to SDP relaxations, providing access to explicit adversarial strategies while respecting the non-convex structure of increasingly complex quantum networks.
\end{abstract}

\maketitle

\section{Introduction}
\label{sec:introduction}

Randomness is a fundamental resource in information processing, with applications ranging from quantum key distribution and secure communication to numerical simulation and randomized algorithms~\cite{scarani2009security,gisin2007quantum,santha1986generating,james1990review}. Although quantum measurements can produce intrinsically probabilistic outcomes, observed unpredictability alone does not establish genuine randomness as it may instead arise from device imperfections or information available to an adversary~\cite{acin2016certified,pirandola2020advances}. Device-independent (DI) and semi-device-independent (SDI) protocols address this challenge by certifying randomness directly from observed measurement statistics, without requiring a complete characterization of the underlying devices~\cite{scarani2012device,pironio2016focus}.

For the past two decades, semidefinite programming (SDP) relaxations, particularly the Navascués–Pironio–Acín (NPA) hierarchy~\cite{navascues2007bounding} and its extensions~\cite{navascues2015bounding,navascues2015characterizing,pozas2019bounding,wolfe2021quantum,roch2025prepare,sarubi2026prepare}, have been standard tools for randomness certification. By optimizing over a hierarchy of outer approximations to the quantum set, these methods provide rigorous upper bounds on adversarial guessing probabilities, and hence lower bounds on the corresponding certified min-entropies. They have been successfully applied to both Bell scenarios~\cite{acin2016optimal,brown2024device} and prepare-and-measure protocols~\cite{passaro2015optimal,brask2017megahertz,sarubi2026randomness,junior2026quantum,alves2026,alves2026harnessing}. As the hierarchy level increases, the outer approximations become tighter, yielding systematically improving bounds that converge asymptotically to the quantum optimum~\cite{navascues2008convergent}.

Despite their power, SDP relaxations leave two important challenges. First, although they provide rigorous bounds, they do not generally identify explicit quantum states, measurements, or adversarial strategies that attain or approach those bounds. Thus, even when the achievable level of randomness is well constrained, the physical mechanisms underlying near-optimal attacks can remain unclear. Second, extending these methods from bipartite scenarios to complex quantum networks is considerably more challenging~\cite{wehner2018quantum,pompili2021realization,poderini2020experimental,chen2021integrated}. In architectures such as the paradigmatic bilocal~\cite{branciard2010characterizing,branciard2012bilocal,carvacho2017experimental,pozas2019bounding} and triangle networks~\cite{fritz2012beyond,renou2019genuine,polino2023experimental}, the independence of multiple sources imposes nonconvex constraints on the set of quantum correlations~\cite{chaves2016polynomial,wolfe2019inflation,tavakoli2022bell}. These constraints are not straightforwardly captured by standard SDP hierarchies, making both rigorous randomness certification and the identification of explicit adversarial strategies particularly difficult in network scenarios~\cite{lee2018towards,wolfe2021quantum,sekatski2023partial,alanon2025certifying,minati2026randomness}.

Here, we propose a complementary framework based on variational quantum optimization~\cite{tilly2022variational,cerezo2021variational}. We parameterize quantum states, measurements, and adversarial operations using variational quantum circuits (VQCs), whose parameters are optimized through gradient-based methods. Each circuit instance specifies an explicit strategy, providing an inner approximation of the set of physically realizable strategies within the chosen ansatz. By directly optimizing differentiable objectives associated with operational randomness quantifiers, such as adversarial guessing probabilities, our approach can identify explicit attacks and achievable bounds. In contrast to the variational lower bound, SDP relaxations provide a rigorous upper bound on the same quantity. Together, these complementary approaches bracket the quantum optimum: agreement between the bounds, up to numerical precision, establishes optimality to that precision, while their gap quantifies the remaining uncertainty. Moreover, network constraints such as source independence can be enforced by construction through circuit architectures tailored to the network structure~\cite{doolittle2023variational}, avoiding the need to impose the corresponding nonconvex constraints explicitly.

We demonstrate the versatility of this framework across several randomness certification scenarios. We first benchmark it in bipartite and multipartite Bell scenarios, recovering optimal adversarial strategies and tight randomness bounds. We then investigate dimension-bounded SDI prepare-and-measure protocols and we apply the method to quantum networks, studying adversarial strategies and randomness certification in the bilocal and triangle scenarios. In these settings, where standard SDP relaxations can be difficult to apply directly, our approach provides explicit adversarial strategies and achievable bounds on their guessing probabilities. 
Moreover, demonstrating that the guessing probability of an eavesdropper is strictly less than one rules out a possible classical explanation and thus serves as an operational criterion for network nonclassicality. This offers a complementary perspective to approaches that search directly for classical explanations, such as the neural-network methods~\cite{canabarro2019machine,krivachy2020neural,girardin2026versatile}. Overall, variational optimization offers a constructive complement to SDP and classical machine learning methods, combining the identification of physically realizable attacks with rigorous outer bounds to characterize certified randomness and non-classicality in increasingly complex quantum scenarios.

\section{Two Complementary Bounds for Certified Randomness}
\label{sec:framework}

Throughout this work, our goal is to quantify how well Eve can guess the outcome of Alice's measurement, given the observed statistics~\cite{acin2012randomness,nieto2014using}. We consider two ways of constraining these statistics: through a scalar witness or by specifying the full observed behavior. Importantly, the operational objective remains the same across all scenarios. What changes is the set of strategies available to Eve, $\mathfrak S$, which is determined by the circuit ansatz, the network topology, and the assumptions about her side information and allowed operations. The optimal guessing probability is therefore defined as

\begin{equation}
p_{\mathrm{guess}}^\star(w)=
\sup_{\substack{\mathcal S\in\mathfrak S\\
W[p_{\mathcal S}]\geq w}}
\sum_x \pi(x)\sum_a p_{\mathcal S}(\mathbf a,\mathbf e=\mathbf a\vert \mathbf x),
\label{eq:optimal_guessing_probability}
\end{equation}
where $\mathbf a$ and $\mathbf x$ are, respectively, a set of measurement outcomes and inputs, $\mathbf e$ is the guess of Eve about the outcome $\mathbf a$, $w$ is the observed value of a given witness $W$, and $\pi(x)$ denotes the input distribution. In particular, choosing $\pi(x)=\delta_{x,x^\star}$ restricts the guessing task to a specific generation setting $x^\star$. In full-behavior certification, the witness constraint $W[p_{\mathcal S}]$ can be supplemented or replaced by requiring the entire behavior to reproduce the observed statistics, $p_{\mathcal S}(\mathbf a\vert\mathbf x)=p_{\mathrm{obs}}(\mathbf a\vert\mathbf x)$. The corresponding conditional min-entropy is given by~\cite{konig2009operational}

\begin{equation}
H_{\min}^\star(A\vert EX;w)
=-\log_2 p_{\mathrm{guess}}^\star(w).
\label{eq:conditional_min_entropy}
\end{equation}

The resulting entropy is scenario dependent, since the restrictions imposed on Eve's quantum registers and measurements determine which information and operations are available to her. These bounds characterize the randomness within the specified adversarial model; obtaining finite-size randomness-extraction rates requires additional analysis~\cite{ArnonFriedman2018}.

We approach this optimization problem from two complementary directions. A variational circuit provides an explicit, physically realizable attack, while an SDP relaxation bounds the performance of all strategies compatible with its constraints. Together, they yield

\begin{equation}
\begin{aligned}
p_{\mathrm{guess}}^{\mathrm{LB}}
&\leq p_{\mathrm{guess}}^\star
\leq p_{\mathrm{guess}}^{\mathrm{UB}},\\
-\log_2 p_{\mathrm{guess}}^{\mathrm{UB}}
&\leq H_{\min}^\star
\leq -\log_2 p_{\mathrm{guess}}^{\mathrm{LB}}.
\end{aligned}
\label{eq:guessing_entropy_bounds}
\end{equation}

The two bounds rely on fundamentally different constructions. In the SDP approach, the physical quantum strategy is replaced by a positive moment matrix satisfying linear relations that follow from the measurement operators. These relations are necessary for a quantum realization, but are not generally sufficient. The resulting SDP therefore optimizes over a larger set than the set of physical strategies, providing an upper bound on Eve's optimal guessing probability. Increasing the hierarchy level introduces additional constraints and can progressively tighten this bound. Extensions to dimension-bounded scenarios and quantum networks incorporate further structural information into the relaxation. The construction of these bounds, including the corresponding support-function envelopes, is detailed in Appendix \ref{app:sdp}.

Variational circuits take the opposite approach. Rather than relaxing the conditions for physical realizability, they explicitly construct quantum strategies within a chosen circuit architecture. Their unitary operations prepare the sources, implement the measurements, and process Eve's side information. In network scenarios, the circuit connectivity can also enforce source independence by construction through disjoint source registers. Once a circuit satisfies the witness or full-behavior constraints within the specified numerical tolerance, it provides an explicit attack whose guessing probability is necessarily achievable. This gives a lower bound on the optimal guessing probability, together with a concrete realization of how Eve can attain it. Of course, optimizing over a finite-depth ansatz and specified adversarial registers does not guarantee global optimality over all quantum strategies. Appendix \ref{app:variational} describes the optimization objectives and the feasibility checks used to identify valid attacks.

The complementarity of these approaches is particularly useful for interpreting the results. The SDP bound guarantees at least $-\log_2 p_{\mathrm{guess}}^{\mathrm{UB}}$ bits of certified min-entropy, whereas the explicit variational attack shows that the optimal min-entropy cannot exceed $-\log_2 p_{\mathrm{guess}}^{\mathrm{LB}}$. When the two bounds agree within numerical precision, they provide strong evidence of optimality within the specified model. When they differ, the gap may reflect limitations of the variational ansatz or optimizer, or a relaxation that is not sufficiently tight; the bounds alone do not distinguish these possibilities. Finally, the horizontal axes in our plots use the effective visibility $v_{\mathrm{ef}}=W_t/W_Q$ where $W_t$ is the target witness value and $W_Q$ its maximal quantum value, whose relation to the physical visibility will depend on the specific case under consideration.

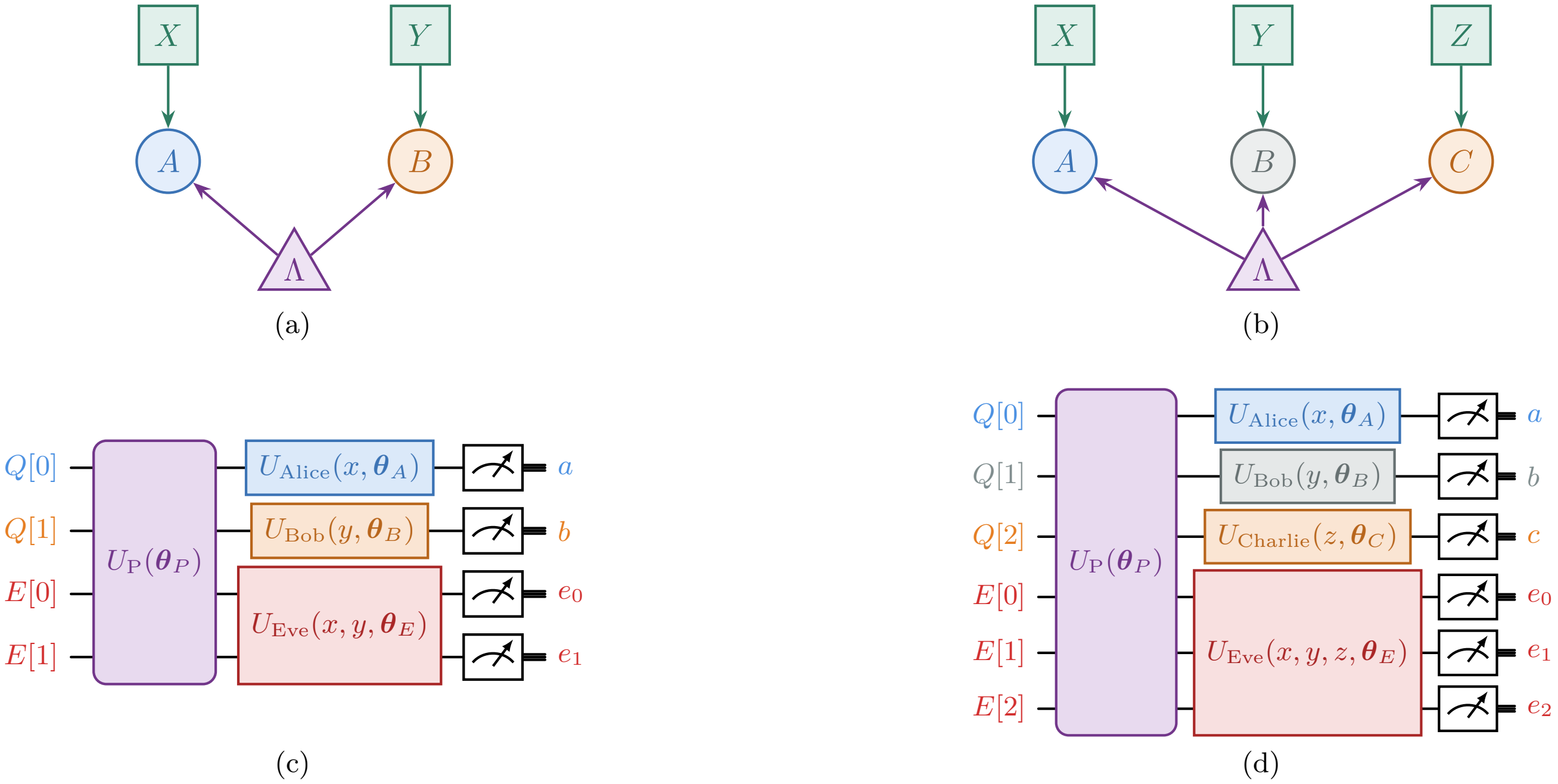
\begin{figure*}[t!]
    \centering
    \begin{subfigure}[b]{0.4\textwidth}
        \centering
        \begin{tikzpicture}[
            scale=1,
            every node/.style={transform shape},
            inputnode/.style={rectangle, draw=daggreen!80!black, fill=daggreen!15, thick, minimum size=6.5mm, inner sep=0pt, font=\normalsize\bfseries, text=daggreen!80!black},
            outnodeA/.style={circle, draw=dagblue!80!black, fill=dagblue!15, thick, minimum size=7mm, inner sep=0pt, font=\normalsize\bfseries, text=dagblue!80!black},
            outnodeB/.style={circle, draw=dagorange!80!black, fill=dagorange!15, thick, minimum size=7mm, inner sep=0pt, font=\normalsize\bfseries, text=dagorange!80!black},
            sourcenode/.style={regular polygon, regular polygon sides=3, draw=dagpurple!80!black, fill=dagpurple!15, thick, minimum size=9mm, inner sep=0pt, font=\normalsize\bfseries, text=dagpurple!80!black},
            arrow/.style={-{Stealth[length=2mm, width=1.5mm]}, thick}
        ]
            \node[inputnode] (X) at (0, 2.0) {$X$};
            \node[inputnode] (Y) at (2.8, 2.0) {$Y$};
            \node[outnodeA] (A) at (0, 0.6) {$A$};
            \node[outnodeB] (B) at (2.8, 0.6) {$B$};
            \node[sourcenode] (L) at (1.4, -0.6) {$\Lambda$};

            \draw[arrow, daggreen!80!black] (X) -- (A);
            \draw[arrow, daggreen!80!black] (Y) -- (B);
            \draw[arrow, dagpurple!80!black] (L) -- (A);
            \draw[arrow, dagpurple!80!black] (L) -- (B);
        \end{tikzpicture}
        \subcaption{}
        \label{fig:bell_dag}
    \end{subfigure}
    \hfill
    \begin{subfigure}[b]{0.4\textwidth}
        \centering
        \begin{tikzpicture}[
            scale=1,
            every node/.style={transform shape},
            inputnode/.style={rectangle, draw=daggreen!80!black, fill=daggreen!15, thick, minimum size=6.5mm, inner sep=0pt, font=\normalsize\bfseries, text=daggreen!80!black},
            outnodeA/.style={circle, draw=dagblue!80!black, fill=dagblue!15, thick, minimum size=7mm, inner sep=0pt, font=\normalsize\bfseries, text=dagblue!80!black},
            outnodeB/.style={circle, draw=daggray!80!black, fill=daggray!15, thick, minimum size=7mm, inner sep=0pt, font=\normalsize\bfseries, text=daggray!80!black},
            outnodeC/.style={circle, draw=dagorange!80!black, fill=dagorange!15, thick, minimum size=7mm, inner sep=0pt, font=\normalsize\bfseries, text=dagorange!80!black},
            sourcenode/.style={regular polygon, regular polygon sides=3, draw=dagpurple!80!black, fill=dagpurple!15, thick, minimum size=9mm, inner sep=0pt, font=\normalsize\bfseries, text=dagpurple!80!black},
            arrow/.style={-{Stealth[length=2mm, width=1.5mm]}, thick}
        ]
            \node[inputnode] (X) at (0, 2.0) {$X$};
            \node[inputnode] (Y) at (2.2, 2.0) {$Y$};
            \node[inputnode] (Z) at (4.4, 2.0) {$Z$};
            
            \node[outnodeA] (A) at (0, 0.6) {$A$};
            \node[outnodeB] (B) at (2.2, 0.6) {$B$};
            \node[outnodeC] (C) at (4.4, 0.6) {$C$};
            
            \node[sourcenode] (L) at (2.2, -0.6) {$\Lambda$};

            \draw[arrow, daggreen!80!black] (X) -- (A);
            \draw[arrow, daggreen!80!black] (Y) -- (B);
            \draw[arrow, daggreen!80!black] (Z) -- (C);
            
            \draw[arrow, dagpurple!80!black] (L) -- (A);
            \draw[arrow, dagpurple!80!black] (L) -- (B);
            \draw[arrow, dagpurple!80!black] (L) -- (C);
        \end{tikzpicture}
        \subcaption{}
        \label{fig:mermin_dag}
    \end{subfigure}

    \par\vspace{1.2em}
    \begin{subfigure}[t]{0.4\textwidth}
        \centering
        \begin{minipage}[c][3.8cm][c]{\linewidth}
\centering
\resizebox{0.96\linewidth}{!}{
        \begin{quantikz}[row sep=0.10cm, column sep=0.25cm]
            \lstick{\textcolor{dagblue}{$Q[0]$}} & \gate[4, style={fill=dagpurple!20, draw=dagpurple!80!black, rounded corners}]{\textcolor{dagpurple!80!black}{U_{\mathrm{P}}(\boldsymbol{\theta}_P)}} & \gate[style={fill=dagblue!20, draw=dagblue!80!black}]{\textcolor{dagblue!80!black}{U_{\mathrm{Alice}}(x, \boldsymbol{\theta}_A)}} & \meter{} & \cw \rstick{\textcolor{dagblue}{$a$}} \\
            \lstick{\textcolor{dagorange}{$Q[1]$}} & & \gate[style={fill=dagorange!20, draw=dagorange!80!black}]{\textcolor{dagorange!80!black}{U_{\mathrm{Bob}}(y, \boldsymbol{\theta}_B)}} & \meter{} & \cw \rstick{\textcolor{dagorange}{$b$}} \\
            \lstick{\textcolor{eveline}{$E[0]$}} & & \gate[2, style={fill=eveline!15, draw=eveline!80!black}]{\textcolor{eveline!80!black}{U_{\mathrm{Eve}}(x, y, \boldsymbol{\theta}_E)}} & \meter{} & \cw \rstick{\textcolor{eveline}{$e_0$}} \\
            \lstick{\textcolor{eveline}{$E[1]$}} & & & \meter{} & \cw \rstick{\textcolor{eveline}{$e_1$}}
        \end{quantikz}
        }
        \end{minipage}
        \subcaption{}
        \label{fig:bell_circuit}
    \end{subfigure}
    \hfill
    \begin{subfigure}[t]{0.4\textwidth}
        \centering
        \begin{minipage}[c][3.8cm][c]{\linewidth}
\centering
\resizebox{0.96\linewidth}{!}{
        \begin{quantikz}[row sep=0.08cm, column sep=0.20cm]
            \lstick{\textcolor{dagblue}{$Q[0]$}} & \gate[6, style={fill=dagpurple!20, draw=dagpurple!80!black, rounded corners}]{\textcolor{dagpurple!80!black}{U_{\mathrm{P}}(\boldsymbol{\theta}_P)}} & \gate[style={fill=dagblue!20, draw=dagblue!80!black}]{\textcolor{dagblue!80!black}{U_{\mathrm{Alice}}(x, \boldsymbol{\theta}_A)}} & \meter{} & \cw \rstick{\textcolor{dagblue}{$a$}} \\
            \lstick{\textcolor{daggray}{$Q[1]$}} & & \gate[style={fill=daggray!20, draw=daggray!80!black}]{\textcolor{daggray!80!black}{U_{\mathrm{Bob}}(y, \boldsymbol{\theta}_B)}} & \meter{} & \cw \rstick{\textcolor{daggray}{$b$}} \\
            \lstick{\textcolor{dagorange}{$Q[2]$}} & & \gate[style={fill=dagorange!20, draw=dagorange!80!black}]{\textcolor{dagorange!80!black}{U_{\mathrm{Charlie}}(z, \boldsymbol{\theta}_C)}} & \meter{} & \cw \rstick{\textcolor{dagorange}{$c$}} \\
            \lstick{\textcolor{eveline}{$E[0]$}} & & \gate[3, style={fill=eveline!15, draw=eveline!80!black}]{\textcolor{eveline!80!black}{U_{\mathrm{Eve}}(x, y, z, \boldsymbol{\theta}_E)}} & \meter{} & \cw \rstick{\textcolor{eveline}{$e_0$}} \\
            \lstick{\textcolor{eveline}{$E[1]$}} & & & \meter{} & \cw \rstick{\textcolor{eveline}{$e_1$}} \\
            \lstick{\textcolor{eveline}{$E[2]$}} & & & \meter{} & \cw \rstick{\textcolor{eveline}{$e_2$}}
        \end{quantikz}
        }
        \end{minipage}
        \subcaption{}
        \label{fig:mermin_circuit}
    \end{subfigure}
    \caption{\textbf{Causal structure and variational quantum circuit architecture for Bell scenarios.} \textbf{(a)} Directed acyclic graph for the CHSH scenario representing the classical inputs $(X,Y)$, the measurement outputs $(A,B)$, and the shared source $\Lambda$. \textbf{(b)} Directed acyclic graph for the tripartite Mermin scenario with inputs $(X,Y,Z)$ and outputs $(A,B,C)$. \textbf{(c)} The CHSH variational circuit. The preparation unitary $U_{\mathrm P}(\boldsymbol\theta_P)$ correlates the system qubits $Q[0]$ and $Q[1]$ with Eve's registers $E[0]$ and $E[1]$. Alice applies $U_{\mathrm{Alice}}(x,\boldsymbol\theta_A)$ and Bob applies $U_{\mathrm{Bob}}(y,\boldsymbol\theta_B)$ to encode their inputs before measurement. Eve applies $U_{\mathrm{Eve}}(x,y,\boldsymbol\theta_E)$ to her registers and measures them to produce outcomes $e_0$ and $e_1$. \textbf{(d)} The Mermin variational circuit, extending the architecture to include Charlie, who applies $U_{\mathrm{Charlie}}(z,\boldsymbol\theta_C)$ to $Q[2]$, and Eve's corresponding unitary $U_{\mathrm{Eve}}(x,y,z,\boldsymbol\theta_E)$ acting on registers $E[0]$ through $E[2]$.}
    \label{fig:benchmark_scenarios_and_circuits}
\end{figure*}

\section{Benchmarking the variational approach in Bell scenarios}
\label{sec:bell_main}

We begin by benchmarking the variational approach in two paradigmatic Bell scenarios: the bipartite CHSH inequality and the tripartite Mermin inequality. The corresponding causal structures and circuit architectures are shown in Figs.~\ref{fig:benchmark_scenarios_and_circuits}(a)--(d). Both circuits follow the general construction introduced in Appendix~\ref{app:variational}. Each of the $N$ parties holds one qubit, while Eve has access to an $N$-qubit register, with $N=2$ for CHSH and $N=3$ for Mermin. An input-independent unitary $U_{\mathrm P}(\boldsymbol\theta_P)$ prepares the joint state. The parties then apply local unitaries conditioned on their respective measurement settings, while Eve performs a joint operation conditioned on the announced inputs. Finally, computational-basis measurements produce the parties' outcomes and Eve's guesses for the full outcome string.

The choice of one qubit per party is motivated by Jordan's lemma, which states that any two dichotomic projective measurements admit a common invariant-subspace decomposition into blocks of dimension at most two~\cite{Masanes2006,Pironio2009}. After a suitable local projective dilation, this allows general pairs of dichotomic measurements to be studied block by block using effective qubit systems. The corresponding block labels may be available to Eve and form part of her side information. Within a fixed block, the joint state of the $N$ parties has dimension $2^N$ and can be purified by adjoining at most $N$ ancillary qubits to Eve. Our circuits therefore model an individual qubit block, including its purification and a projective guessing measurement implemented through Eve's final unitary and computational-basis readout. They do not, however, explicitly include arbitrary mixtures over different Jordan blocks or additional ancillas allowing general POVMs on Eve's register. These restrictions define the variational ansatz and should be kept in mind when interpreting the resulting bounds.

\begin{figure*}[t!]
    \centering
    \begin{subfigure}[t]{0.45\textwidth}
        \centering
        \includegraphics[width=\linewidth]{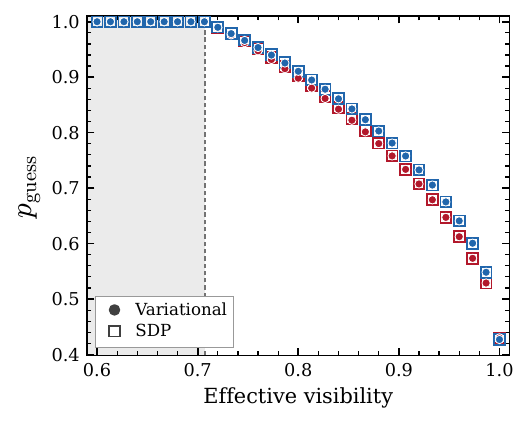}
        \subcaption{}
        \label{fig:chsh_result}
    \end{subfigure}
    \hfill
    \begin{subfigure}[t]{0.45\textwidth}
        \centering
        \includegraphics[width=\linewidth]{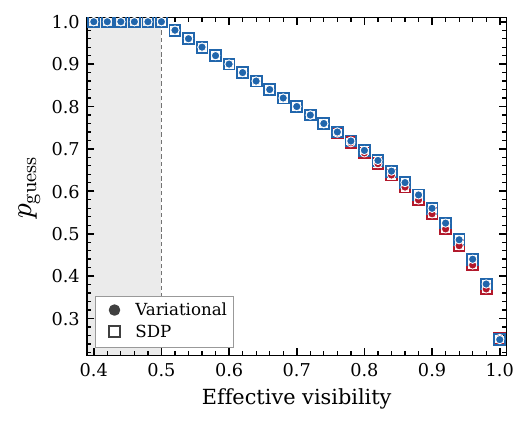}
        \subcaption{}
        \label{fig:mermin_result}
    \end{subfigure}
    \caption{\textbf{Guessing probabilities as a function of the effective visibility}. (a) CHSH scenario, generation setting $(x,y)=(0,0)$; (b) Mermin scenario, generation setting $(x,y,z)=(0,0,0)$. Squares are SDP upper bounds and circles are variational lower bounds on $p_{\mathrm{guess}}$. Blue markers correspond to optimizations constrained by the full observed distribution (full-behavior constraints), and red markers to optimizations constrained only by the value of the inequality (witness-only constraints). The horizontal axis is the effective visibility $v_{\mathrm{ef}}=W_t/W_Q$, where $W_t$ is the target witness value and $W_Q$ its maximal quantum value: $W=S$ with $W_Q=2\sqrt2$ for CHSH, and $W=M$ with $W_Q=4$ for Mermin. For the noisy families of Eqs.~\eqref{eq:chsh_reference_state} and~\eqref{eq:mermin_target}, $v_{\mathrm{ef}}=v$. Gray areas mark the classical (local) regimes, $v_{\mathrm{ef}}\leq1/\sqrt2$ for CHSH and $v_{\mathrm{ef}}\leq1/2$ for Mermin. The SDP upper bounds in both panels are computed at level $3$ of the NPA hierarchy for both constraint types.}
    \label{fig:bell_combined_results}
\end{figure*}

For the CHSH scenario~\cite{Clauser1969}, Alice and Bob receive binary inputs $x,y$ and produce binary outcomes $a,b$. Their correlation functions are
\begin{equation}
 E_{xy}=\sum_{a,b}(-1)^{a+b}p(a,b\vert x,y),
\end{equation}
from which the CHSH expression is constructed as
\begin{equation}
 S=E_{00}+E_{01}+E_{10}-E_{11},
 \label{eq:chsh}
\end{equation}
with $|S|\leq2$ for local correlations and $|S|\leq2\sqrt2$ for quantum correlations~\cite{Tsirelson1980}. We focus on the visibility-dependent family
\begin{equation}
 p_v(a,b\vert x,y)=\frac14\left[1+\frac{v}{\sqrt2}(-1)^{a+b+xy}\right],
\end{equation}
which is realized by the noisy Bell state
\begin{equation}
 \rho_v=v\,\ketbra{\Phi^+}+(1-v)\,\iden/4,
 \label{eq:chsh_reference_state}
\end{equation}
where $|\Phi^+\rangle=(|00\rangle+|11\rangle)/\sqrt2$ and $0\leq v\leq1$. The corresponding optimal measurements are $A_0=Z$, $A_1=X$, and $B_{0,1}=(Z\pm X)/\sqrt2$. This family interpolates between white noise and the maximally violating quantum realization, with
\begin{equation}
 S(v)=2\sqrt2v.
\end{equation}
The local threshold is therefore $v=1/\sqrt2$. Below this threshold, the target behavior admits a local hidden-variable decomposition, so Eve can in principle hold the underlying classical variable and predict the outcomes perfectly. Accordingly, $p_{\mathrm{guess}}^\star=1$ in this regime.

At the opposite endpoint, maximal CHSH violation self-tests the reference quantum realization. In this case, the optimal probability for Eve to guess Alice's and Bob's joint outcome at the generation setting $(x,y)=(0,0)$ is~\cite{Kaniewski2016}
\begin{equation}
\begin{aligned}
p_{\mathrm{guess}}^\star&=\frac{1+1/\sqrt2}{4}\simeq0.426777,\\
H_{\min}^\star&\simeq1.228447\ \text{bits}.
\end{aligned}
\end{equation}
This value follows from the largest joint outcome probability of the ideal CHSH realization, since maximal violation fixes the underlying state and measurements, up to local isometries, and decouples Eve from the outcomes. The endpoint is the same whether the optimization is constrained by the CHSH witness alone or by the full behavior.

We next consider the three-party Mermin scenario~\cite{Mermin1990}. For three parties with binary inputs $x,y,z$ and outcomes $a,b,c$, define
\begin{equation}
 E_{xyz}=\sum_{a,b,c}(-1)^{a+b+c}p(a,b,c\vert xyz).
\end{equation}
The Mermin expression is
\begin{equation}
 M=E_{000}-E_{011}-E_{101}-E_{110},
 \label{eq:mermin}
\end{equation}
with $|M|\leq2$ for local correlations and $|M|\leq4$ for quantum correlations. The maximal quantum value is attained by the GHZ state $(|000\rangle+|111\rangle)/\sqrt2$, with each party measuring $X$ for input $0$ and $Y$ for input $1$. To study the robustness of randomness certification away from maximal violation, we consider the visibility-dependent family
\begin{equation}
 p_v(abc\vert xyz)=\tfrac18\big[1+v(-1)^{a+b+c}
 \cos\!\big(\tfrac\pi2(x+y+z)\big)\big],
 \label{eq:mermin_target}
\end{equation}
for which $M=4v$ and the local threshold is $v=1/2$.

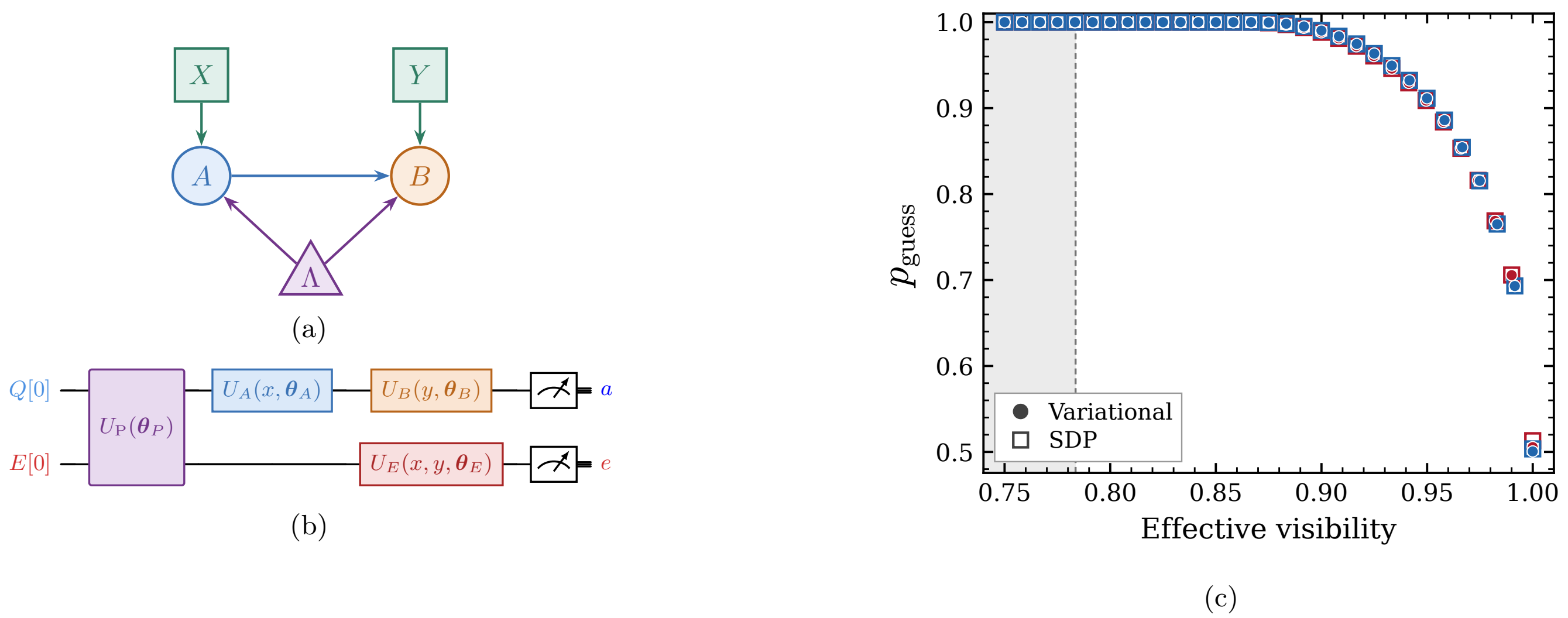
\begin{figure*}[t!]
    \centering
    \begin{minipage}[c]{0.4\textwidth}
        \centering
        \begin{subfigure}[t]{\linewidth}
            \centering
            \begin{tikzpicture}[
                scale=0.95,
                inputnode/.style={rectangle,draw=daggreen!80!black,
                    fill=daggreen!15,thick,minimum size=6mm,
                    inner sep=0pt,font=\small,text=daggreen!80!black},
                outnodeA/.style={circle,draw=dagblue!80!black,
                    fill=dagblue!15,thick,minimum size=6.5mm,
                    inner sep=0pt,font=\small,text=dagblue!80!black},
                outnodeB/.style={circle,draw=dagorange!80!black,
                    fill=dagorange!15,thick,minimum size=6.5mm,
                    inner sep=0pt,font=\small,text=dagorange!80!black},
                sourcenode/.style={regular polygon,regular polygon sides=3,
                    draw=dagpurple!80!black,fill=dagpurple!15,
                    thick,minimum size=8mm,inner sep=0pt,
                    font=\small,text=dagpurple!80!black},
                arrow/.style={-{Stealth[length=1.8mm,width=1.3mm]},thick}
            ]
                \node[inputnode] (X) at (0,1.8) {$X$};
                \node[inputnode] (Y) at (2.6,1.8) {$Y$};
                \node[outnodeA] (A) at (0,0.6) {$A$};
                \node[outnodeB] (B) at (2.6,0.6) {$B$};
                \node[sourcenode] (L) at (1.3,-0.6) {$\Lambda$};
                \draw[arrow,daggreen!80!black] (X)--(A);
                \draw[arrow,daggreen!80!black] (Y)--(B);
                \draw[arrow,dagblue!80!black] (A)--(B);
                \draw[arrow,dagpurple!80!black] (L)--(A);
                \draw[arrow,dagpurple!80!black] (L)--(B);
            \end{tikzpicture}
            \subcaption{}
            \label{fig:pam_dag_panel}
        \end{subfigure}
        \vspace{2mm}
        \begin{subfigure}[t]{\linewidth}
            \centering
            \resizebox{\linewidth}{!}{
            \begin{quantikz}[
                row sep=0.45cm,
                column sep=0.20cm
            ]
                \lstick{\textcolor{dagblue}{$Q[0]$}}
                & \qw
                & \gate[2,style={fill=dagpurple!20,
                    draw=dagpurple!80!black,rounded corners=1pt}]
                    {\textcolor{dagpurple!80!black}{U_{\mathrm P}(\boldsymbol\theta_P)}}
                & \qw
                & \gate[style={fill=dagblue!20,draw=dagblue!80!black}]
                    {\textcolor{dagblue!80!black}{U_A(x,\boldsymbol\theta_A)}}
                & \qw
                & \gate[style={fill=dagorange!20,draw=dagorange!80!black}]
                    {\textcolor{dagorange!80!black}{U_B(y,\boldsymbol\theta_B)}}
                & \qw
                & \meter{}
                & \cw\rstick{\rev{$a$}}
                \\
                \lstick{\textcolor{eveline}{$E[0]$}}
                & \qw
                &
                & \qw
                & \qw
                & \qw
                & \gate[style={fill=eveline!15,draw=eveline!80!black}]
                    {\textcolor{eveline!80!black}{U_E(x,y,\boldsymbol\theta_E)}}
                & \qw
                & \meter{}
                & \cw\rstick{\textcolor{eveline}{$e$}}
            \end{quantikz}
            }
            \subcaption{}
            \label{fig:pam_circuit_panel}
        \end{subfigure}
    \end{minipage}
    \hfill
    \begin{subfigure}[c]{0.45\textwidth}
        \centering
        \includegraphics[width=\linewidth]{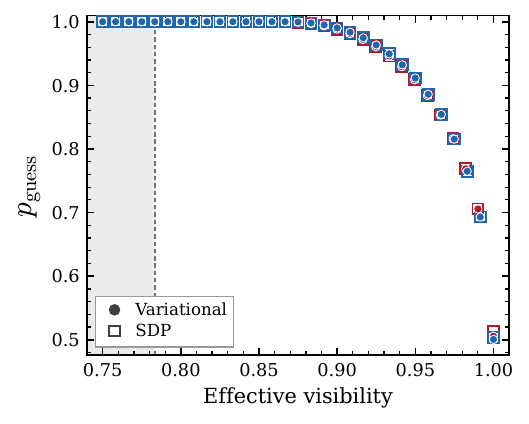}
        \subcaption{}
        \label{fig:pam_optimization}
    \end{subfigure}
    \caption{\textbf{Prepare-and-measure randomness certification.} (a) Causal structure, (b) Variational circuit, and (c) Guessing probability at $(x,y)=(2,1)$. Lines are SDP upper bounds computed at level $2$ of the Navascués--Vértesi hierarchy with fixed dimension $d=2$. Markers are variational lower bounds. Blue and red denote witness-only and full-behavior constraints.}
    \label{fig:pam_integrated_panel}
\end{figure*}

At maximal violation, the amount of randomness available to Alice, Bob, and Charlie depends on their input settings. For $xyz=000$, only four of the eight possible outcome strings occur, each with probability $1/4$. Eve's optimal guessing probability is therefore $1/4$, corresponding to two bits of min-entropy. For $xyz=111$, all eight outcomes are equally likely, giving $p_{\mathrm{guess}}^\star=1/8$ and three bits of min-entropy. These values illustrate how the choice of generation setting can affect the amount of certifiable randomness, even for the same underlying quantum realization.

The $111$ setting is particularly interesting when moving away from maximal violation. Indeed, Eq.~\eqref{eq:mermin_target} gives $p_v(abc\vert 111)=1/8$
for every visibility $v$. Thus, the observed outcome distribution is completely uniform throughout the entire family, even though the randomness certified against Eve can range from zero to three bits. Uniform local statistics alone do not guarantee unpredictability to an adversary: the relevant information is contained in the correlations between the outcomes, the other measurement settings, and Eve's side information. This makes the Mermin scenario a useful test of the additional information provided by full-behavior constraints beyond the single Mermin witness. In particular, demonstrating a strict improvement from full-behavior certification requires an SDP upper bound under the full-behavior constraints that lies below an achievable guessing-probability lower bound obtained with witness-only constraints.

Figure~\ref{fig:chsh_result} and Figure~\ref{fig:mermin_result} compare the variational lower bounds (circles) and SDP upper bounds (squares) across the effective visibility range for optimizations targeting the inequality bound (blue) and the full probability distribution (red). As can be seen, there is no significant gap between the the upper and lower bounds. For the CHSH scenario, the variational $p_{\text{guess}}$ remains $1$ in the classical region and decreases monotonically to $\approx 0.4299$ (red) and $\approx 0.4270$ (blue), closely matching the final SDP values of $\approx 0.4299$ (red) and $\approx 0.4272$ (blue). Figure~\ref{fig:mermin_result} presents the analogous comparison for the Mermin scenario, where the gray area ($V_{\text{Eff}} \leq 1/2$) denotes the classical region. The variational $p_{\text{guess}}$ remains $1$ within the classical region and decreases monotonically to $p_{\text{guess}} \approx 0.2528$ (red) and $p_{\text{guess}} \approx 0.2501$ (blue), which is close to the final SDP values of $\approx 0.2528$ (red) and $\approx 0.2505$ (blue).

\section{Prepare-and-Measure Certification}
\label{sec:pam_main}

We next consider a prepare-and-measure (PM) scenario, which provides a particularly simple setting for studying randomness certification under a dimension constraint. Alice receives an input $x\in\{0,1,2\}$ and prepares a quantum system that she sends to Bob. Bob chooses a measurement $y\in\{0,1\}$ and records a binary outcome $a\in\{0,1\}$. We assume that the communicated system is a single qubit and that Alice and Bob share no entanglement. Their inputs are chosen independently of the devices and of Eve, and no additional quantum system is communicated between the parties during a round. Preshared classical randomness is allowed and may be available to Eve. After the inputs $(x,y)$ are publicly announced, Eve attempts to guess Bob's outcome but has no direct access to it. These assumptions define the semi-device-independent (SDI) setting in which we investigate the adversarial guessing probability.

A central feature of this protocol is that three possible preparations must be encoded into a two-dimensional quantum system. This restriction can be tested through a dimension witness introduced by Gallego et al.~\cite{Gallego2010}. Defining
\begin{equation}
E_{xy}=P(a=0\vert x,y)-P(a=1\vert x,y),
\end{equation}
the corresponding witness is
\begin{equation}
 S_3=\left|E_{00}+E_{01}+E_{10}-E_{11}-E_{20}\right|\leq 3,
 \label{eq:pam_witness}
\end{equation}
where the bound holds for any classical strategy communicating at most one bit. To understand the origin of this bound, note that three possible inputs must be encoded into only two classical messages. Consequently, at least two inputs must share the same message, restricting the correlations that Bob can produce. Since shared classical randomness cannot improve the maximum of this linear witness, the bound also holds for stochastic classical strategies. Quantum communication, on the other hand, allows the witness to exceed this classical limit.

For a qubit, the maximal quantum value is~\cite{Gallego2010}
\begin{equation}
 S_3^{\max}=1+2\sqrt{2}\approx 3.83,
 \label{eq:pam_quantum_max}
\end{equation}
attained by the following preparation and measurement configuration. Bob measures $\sigma_z$ for $y=0$ and $\sigma_x$ for $y=1$, while Alice prepares pure qubit states with Bloch vectors
\[
 \boldsymbol n_0=\frac{\hat{\boldsymbol z}+\hat{\boldsymbol x}}{\sqrt2},\qquad
 \boldsymbol n_1=\frac{\hat{\boldsymbol z}-\hat{\boldsymbol x}}{\sqrt2},\qquad
 \boldsymbol n_2=-\hat{\boldsymbol z}.
\]
The resulting value exceeds the classical one-bit bound, demonstrating the advantage of quantum communication under the assumed dimension constraint.

To investigate the robustness of randomness certification, we consider a visibility-dependent family obtained by adding isotropic noise to this optimal quantum realization. Writing $\boldsymbol m_0=\hat{\boldsymbol z}$ and $\boldsymbol m_1=\hat{\boldsymbol x}$ for Bob's measurement directions, the target statistics are
\begin{equation}
    p_v(a \vert x,y) = \frac{1}{2}\big[1 + v (-1)^a (\boldsymbol{n}_x \cdot \boldsymbol{m}_y) \big],
    \label{eq:pam_target}
\end{equation}
where $0\leq v\leq1$ is the visibility. Equivalently, the corresponding preparations are described by
\[
\rho_x(v)=\frac{1}{2}\left(\iden+v\,\boldsymbol n_x\cdot\boldsymbol\sigma\right).
\]
The resulting witness value is
\begin{equation}
 S_3(v)=v(1+2\sqrt2),
\end{equation}
so that the target behavior crosses the classical one-bit threshold at
\begin{equation}
 v^\star=\frac{3}{1+2\sqrt2}\approx0.784.
\end{equation}
Below this threshold, the witness alone no longer rules out a classical one-bit explanation.

We focus on Eve's ability to guess Bob's outcome for the input pair $(x,y)=(2,1)$, which is deliberately excluded from the witness in Eq.~\eqref{eq:pam_witness}. This choice is particularly useful because $\boldsymbol n_2$ is orthogonal to $\boldsymbol m_1$, and consequently $p_v(a\vert 2,1)=1/2$ for every visibility. The observed outcome distribution is therefore perfectly uniform throughout the entire noisy family, even though the amount of randomness that can be certified against Eve need not remain constant. In other words, knowing the marginal distribution at the generation setting is not sufficient to determine Eve's guessing probability. The correlations involving the other preparation and measurement settings provide additional information about the possible quantum strategies and Eve's side information. This makes the scenario a useful test of how much can be gained by constraining the full observed behavior rather than only the dimension witness.

The variational circuit used to investigate these strategies is shown in Fig.~\ref{fig:pam_circuit_panel}, alongside the corresponding causal structure in Fig.~\ref{fig:pam_dag_panel}. The architecture is adapted to the SDI communication constraint: the only quantum system transmitted from Alice to Bob is the qubit $Q[0]$, while Eve holds an ancillary qubit $E[0]$. Since a qubit state has rank at most two, a single ancillary qubit is sufficient to purify each preparation. An input-independent unitary $U_{\mathrm P}(\boldsymbol{\theta}_P)$ first prepares a joint pure state across the communication and ancillary registers. Alice then encodes her input through the local unitary $U_{\mathrm{Alice}}(x,\boldsymbol{\theta}_A)$, acting only on $Q[0]$. Bob's measurement is implemented by $U_{\mathrm{Bob}}(y,\boldsymbol{\theta}_B)$ on the same communication register, followed by a computational-basis measurement. Thus, the circuit does not introduce additional quantum communication or enlarge the transmitted Hilbert space beyond the prescribed qubit. After learning the inputs, Eve applies $U_{\mathrm{Eve}}(x,y,\boldsymbol{\theta}_E)$ to her ancillary register and measures it in the computational basis to produce her guess $e$.

\begin{figure*}[t!]
    \centering
    \begin{subfigure}[b]{0.48\textwidth}
        \centering
        \begin{tikzpicture}[x=1cm,y=1cm]
            \node[party,draw=cA,fill=cA!10,text=cA] (A) at (0,0) {$A$};
            \node[party,draw=cB,fill=cB!10,text=cB] (B) at (1.65,0) {$B$};
            \node[party,draw=cC,fill=cC!10,text=cC] (C) at (3.3,0) {$C$};
            
            \node[setting, draw=green!60!black, text=green!60!black] (X) at (0,0.85) {$X$};
            \node[setting, draw=green!60!black, text=green!60!black] (Z) at (3.3,0.85) {$Z$};
            
            \draw[arr, green!60!black] (X)--(A); \draw[arr, green!60!black] (Z)--(C);
            \node[source,text=cS] (G) at (0.65,-1.05) {$\Gamma$};
            \node[source,text=cS] (D) at (2.65,-1.05) {$\Delta$};
            \draw[arr,cS] (G)--(A); \draw[arr,cS] (D)--(C);
            \node[eve,text=cE] (E) at (0.65,-2.05) {$E_1$};
            \node[eve,text=cE] (F) at (2.65,-2.05) {$E_2$};
            \draw[arr,cS] (G)--(B); \draw[arr,cS] (D)--(B);
            \draw[earr] (G)--(E); \draw[earr] (D)--(F);
        \end{tikzpicture}
        \subcaption{}
        \label{fig:de_dag}
    \end{subfigure}
    \hfill
    \begin{subfigure}[b]{0.48\textwidth}
        \centering
        \begin{tikzpicture}[x=1cm,y=1cm]
            \node[party,draw=cA,fill=cA!10,text=cA] (A) at (0,0) {$A$};
            \node[party,draw=cB,fill=cB!10,text=cB] (B) at (1.65,0) {$B$};
            \node[party,draw=cC,fill=cC!10,text=cC] (C) at (3.3,0) {$C$};
            
            \node[setting, draw=green!60!black, text=green!60!black] (X) at (0,0.85) {$X$};
            \node[setting, draw=green!60!black, text=green!60!black] (Z) at (3.3,0.85) {$Z$};
            
            \draw[arr, green!60!black] (X)--(A); \draw[arr, green!60!black] (Z)--(C);
            \node[source,text=cS] (G) at (0.65,-1.05) {$\Gamma$};
            \node[source,text=cS] (D) at (2.65,-1.05) {$\Delta$};
            \draw[arr,cS] (G)--(A); \draw[arr,cS] (D)--(C);
            \node[latent,text=cE] (L) at (1.65,-1.05) {$\Lambda$};
            \node[eve,text=cE] (E) at (1.65,-2.05) {$E$};
            \draw[arr,cS] (G)--(L); \draw[arr,cS] (D)--(L);
            \draw[arr,cE] (L)--(B); \draw[earr] (L)--(E);
        \end{tikzpicture}
        \subcaption{}
        \label{fig:se_dag}
    \end{subfigure}

    \vspace{0.2em}

    \begin{subfigure}[t]{0.48\textwidth}
        \centering
        \resizebox{0.97\linewidth}{!}{
            \begin{tikzpicture}[x=1cm,y=1cm]
                \foreach \y/\lab/\col in {0/Q[0]/cA, -0.7/E[0]/cE, -1.4/Q[1]/cB, -2.1/Q[2]/cB, -2.8/E[1]/cE, -3.5/Q[3]/cC}{
                    \node[anchor=east,text=\col,font=\small] at (-0.08,\y) {$\lab$};
                    \draw[\col, thick] (0,\y) -- (6.75,\y);
                    \draw[\col, thick, double, double distance=1.5pt] (6.75,\y) -- (7.3,\y);
                }
                
                \gbox{1.2}{0}{-1.4}{1.4}{\textcolor{cS}{$U_\Gamma(\boldsymbol{\theta}_\Gamma)$}}{cS}
                \gbox{1.2}{-2.1}{-3.5}{1.4}{\textcolor{cS}{$U_\Delta(\boldsymbol{\theta}_\Delta)$}}{cS}
                
                \smallgate{3.1}{0}{\textcolor{cA}{$U_A(x, \boldsymbol{\theta}_A)$}}{cA}
                \smallgate{3.1}{-3.5}{\textcolor{cC}{$U_C(z, \boldsymbol{\theta}_C)$}}{cC}
                \gbox{3.1}{-1.4}{-2.1}{1.2}{\textcolor{cB}{$U_B(\boldsymbol{\theta}_B)$}}{cB}
                
                \smallgate{5.0}{-0.7}{\textcolor{cE}{$U_{E_1}(x,z, \boldsymbol{\theta}_{E_1})$}}{cE}
                \smallgate{5.0}{-2.8}{\textcolor{cE}{$U_{E_2}(x,z, \boldsymbol{\theta}_{E_2})$}}{cE}
                
                \foreach \y in {0,-0.7,-1.4,-2.1,-2.8,-3.5}{\meas{6.75}{\y}}
                \foreach \y/\lab/\col in {0/a/cA, -1.4/b_1/cB, -2.1/b_2/cB, -3.5/c/cC}{
                    \node[anchor=west,text=\col,font=\small] at (7.3,\y) {$\lab$};
                }
                \node[anchor=west,text=cE,font=\small] at (7.3,-0.7) {$e_1$};
                \node[anchor=west,text=cE,font=\small] at (7.3,-2.8) {$e_2$};
            \end{tikzpicture}
        }
        \subcaption{}
        \label{fig:de_circuit}
    \end{subfigure}
    \hfill
    \begin{subfigure}[t]{0.48\textwidth}
        \centering
        \resizebox{0.97\linewidth}{!}{
            \begin{tikzpicture}[x=1cm,y=1cm]
                \foreach \y/\lab/\col in {0/Q[0]/cA, -0.7/E[0]/cE, -1.4/Q[1]/cB, -2.1/Q[2]/cB, -2.8/E[1]/cE, -3.5/Q[3]/cC}{
                    \node[anchor=east,text=\col,font=\small] at (-0.08,\y) {$\lab$};
                    \draw[\col, thick] (0,\y) -- (7.75,\y);
                    \draw[\col, thick, double, double distance=1.5pt] (7.75,\y) -- (8.3,\y);
                }
                
                \gbox{1.2}{0}{-1.4}{1.4}{\textcolor{cS}{$U_\Gamma(\boldsymbol{\theta}_\Gamma)$}}{cS}
                \gbox{1.2}{-2.1}{-3.5}{1.4}{\textcolor{cS}{$U_\Delta(\boldsymbol{\theta}_\Delta)$}}{cS}
                
                \smallgate{3.0}{0}{\textcolor{cA}{$U_A(x, \boldsymbol{\theta}_A)$}}{cA}
                \smallgate{3.0}{-3.5}{\textcolor{cC}{$U_C(z, \boldsymbol{\theta}_C)$}}{cC}
                
                \gbox{4.9}{-0.7}{-2.8}{1.8}{\textcolor{cE}{$U_E(x,z, \boldsymbol{\theta}_E)$}}{cE}
                
                \gbox{6.6}{-1.4}{-2.1}{1.2}{\textcolor{cB}{$U_B(\boldsymbol{\theta}_B)$}}{cB}
                
                \foreach \y in {0,-0.7,-1.4,-2.1,-2.8,-3.5}{\meas{7.75}{\y}}
                \foreach \y/\lab/\col in {0/a/cA, -1.4/b_1/cB, -2.1/b_2/cB, -3.5/c/cC}{
                    \node[anchor=west,text=\col,font=\small] at (8.3,\y) {$\lab$};
                }
                \node[anchor=west,text=cE,font=\small] at (8.3,-0.7) {$e_1$};
                \node[anchor=west,text=cE,font=\small] at (8.3,-2.8) {$e_2$};
            \end{tikzpicture}
        }
        \subcaption{}
        \label{fig:se_circuit}
    \end{subfigure}
    
 \caption{\textbf{Causal structures and variational circuits for bilocal adversarial models.} \textbf{(a)} Directed acyclic graph for the disjoint Eve (DE) model, where independent sources $\Gamma$ and $\Delta$ are intercepted by separate adversaries $E_1$ and $E_2$. \textbf{(b)} Directed acyclic graph for the shared Eve (SE) model, which permits joint processing of the sources via a shared latent node $\Lambda$. \textbf{(c)} Variational circuit for the DE architecture. The independent source unitaries $U_\Gamma(\boldsymbol{\theta}_\Gamma)$ and $U_\Delta(\boldsymbol{\theta}_\Delta)$ correlate the system qubits with independent environment registers $E[0]$ and $E[1]$. \textbf{(d)} Variational circuit for the SE architecture, extending the model to allow a joint unitary attack $U_E(x,z, \boldsymbol{\theta}_E)$ acting collectively on both environment registers. }
    \label{fig:bilocal_dags_circuits}
\end{figure*}
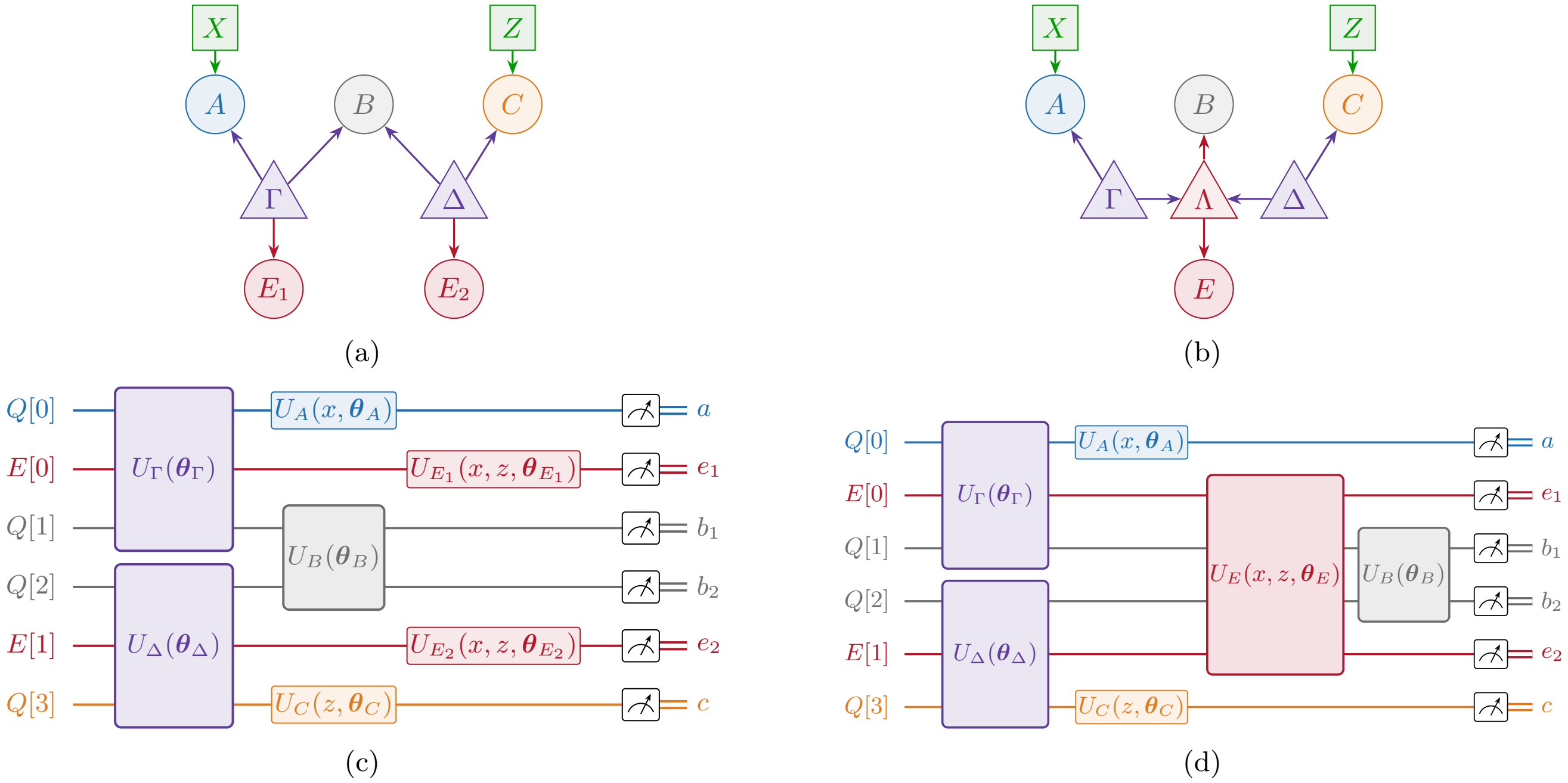

Figure~\ref{fig:pam_optimization} compares the variational lower bounds (circles) and SDP upper bounds (squares) for the witness-only (blue) and full-behavior constraints (red). The distinction between the two constraint models is particularly evident below the classical region ($v_{Eff} \leq 0.784$) shaded in gray. When only the witness is imposed, a classical one-bit strategy can reproduce a value of $S_3$ up to $3$ while allowing Eve to predict Bob's outcome perfectly at the chosen generation setting. Consequently, the witness-only guessing probability reaches $p_{\mathrm{guess}}^\star=1$ throughout this regime, and no randomness can be certified from the witness alone.

At the opposite endpoint, corresponding to the maximal quantum value $v_{\mathrm{ef}}=1$, the full-behavior SDP certifies one bit of randomness for the selected generation setting. This is particularly significant because the observed outcome remains uniformly distributed even when the visibility is reduced: it is the constraints imposed by the complete set of preparation and measurement statistics, rather than the marginal distribution at the generation setting, that restrict Eve's possible information. The variational result was $p_{guess} \approx 0.5056$ (red) and $p_{guess} \approx 0.5006$ (blue), closely matching the final SDP values of $p_{guess} \approx 0.5057$ (red) and $p_{guess} \approx 0.5011$ (blue). 

At intermediate visibilities, the variational and SDP bounds did coincide. The gap between the inequality and distributions approaches was tight. The results therefore illustrate both the usefulness of combining inner and outer approximations and the importance of interpreting the remaining gap in light of the computational limitations of the SDP hierarchy and the variational optimization.

\section{Randomness certification in Quantum Networks}

The scenarios considered so far involve either a single shared quantum source or a single quantum system communicated between two parties. Quantum networks introduce an additional structural feature: multiple independent sources distribute quantum systems to different nodes. This independence is not merely an assumption about the experimental preparation; it imposes additional constraints on the set of physically admissible correlations and, consequently, on the strategies available to an adversary. At the same time, the network topology creates different possibilities for how Eve can access and process information originating from the sources. These features make randomness certification in quantum networks particularly challenging, but also open up new opportunities for exploiting source independence~\cite{wehner2018quantum,pompili2021realization,poderini2020experimental,chen2021integrated}.

Our variational approach is naturally suited to these scenarios because source independence can be enforced directly through circuit architectures built from disjoint preparation registers. We first investigate the bilocal network, the simplest nontrivial quantum network involving two independent sources, and compare two adversarial models with different assumptions about Eve's access to the network. We then turn to the triangle network, where the independent sources connect all three parties and give rise to a different set of nonclassical correlations~\cite{carvacho2017experimental,renou2019genuine,polino2023experimental}.

\subsection{Bilocal scenario: Separating Two Adversarial Models}
\label{sec:bilocal_main}

The bilocal network consists of two independent sources, $\Gamma$ and $\Delta$, connecting three parties arranged in a chain. Source $\Gamma$ distributes systems to Alice and Bob, while source $\Delta$ distributes systems to Bob and Charlie~\cite{branciard2012bilocal}. Bob is therefore the central node, receiving one subsystem from each source, whereas Alice and Charlie hold the outer systems. The defining feature of this architecture is the independence of the two source preparations, expressed quantum mechanically as
\begin{equation}
\rho_{ABC}=\rho_{AB_1}\otimes\rho_{B_2C},
\label{eq:bilocal_state}
\end{equation}
where Bob's system consists of two subsystems, $B=B_1B_2$.

Alice and Charlie independently choose binary inputs $x,z$ and obtain binary outcomes $a,c$, respectively. Bob performs a fixed four-outcome joint measurement on $B_1B_2$, with outcomes labeled by the pair $b=(b_1,b_2)$. The resulting quantum behavior is
\begin{equation}
 p(abc|xz)=\tr\!\left[\rho_{ABC}(A_{a|x}\otimes B_b\otimes C_{c|z})\right],
 \label{eq:bilocal_behavior}
\end{equation}
where $A_{a|x}$, $B_b$, and $C_{c|z}$ denote the corresponding measurement operators. We assume that the inputs are chosen independently of the sources and Eve, and that the three parties do not communicate during a round. In particular, Bob has no measurement input and performs the same joint measurement in every round.

An important consequence of source independence is that the resulting correlations cannot, in general, be characterized using the usual Bell framework with a single shared hidden variable. Instead, classical explanations must account for two statistically independent sources. This restriction can be tested using the Branciard--Rosset--Gisin--Pironio (BRGP) bilocal inequality~\cite{branciard2012bilocal},
\begin{equation}
 I_{\mathrm{BRGP}}=\sqrt{|I_{14}|}+\sqrt{|J_{14}|}\leq1,
\label{eq:brgp}
\end{equation}
where
\begin{equation}
\begin{aligned}
 I_{14}&=\frac14\sum_{x,z}\langle A_xB^0C_z\rangle,\\
 J_{14}&=\frac14\sum_{x,z}(-1)^{x+z}\langle A_xB^1C_z\rangle,
\end{aligned}
\label{eq:brgp_terms}
\end{equation}
with $A_x=\sum_a(-1)^aA_{a|x}$ and $C_z=\sum_c(-1)^cC_{c|z}$ denoting Alice's and Charlie's observables, respectively, and $B^j=\sum_b(-1)^{b_{j+1}}B_b$ for $j\in\{0,1\}$. A violation of Eq.~\eqref{eq:brgp} rules out any classical model in which the two sources distribute independent hidden variables. Thus, unlike a standard Bell inequality, this witness probes not only the nonclassicality of the correlations but also their compatibility with the assumed causal structure of the network.

As a reference realization, we consider two maximally entangled states $|\Phi^+\rangle$, one distributed by each source, and a complete Bell-state measurement (BSM) performed by Bob. Alice and Charlie use the observables
\begin{equation}
A_x=\frac{\sigma_z+(-1)^x\sigma_x}{\sqrt{2}},
\qquad
C_z=\frac{\sigma_z+(-1)^z\sigma_x}{\sqrt{2}}.
\end{equation}
The two bits associated with Bob's Bell-state outcome identify the eigenvalues of the commuting observables
\begin{equation}
B^0=\sigma_z\otimes\sigma_z,
\qquad
B^1=\sigma_x\otimes\sigma_x.
\end{equation}
With this convention, $b_1$ identifies the Bell-state parity and $b_2$ its phase.

To investigate the robustness of randomness certification, we extend this ideal realization to noisy sources. Specifically, both sources distribute identical noisy Bell states,
\begin{equation}
\rho_{AB_1}=\rho_{B_2C}=\rho_v,
\qquad
\rho_v=v\,\ketbra{\Phi^+}+(1-v)\,\iden/4,
\end{equation}
where $0\leq v\leq1$ is the visibility. The ideal entangled-source realization is recovered at $v=1$, whereas decreasing the visibility introduces white noise independently at each source. For the measurement configuration above, the two terms entering the BRGP inequality become $I_{14}=J_{14}=\frac{v^2}{2}$, and hence $I_{\mathrm{BRGP}}=\sqrt{2v^2}$. The bilocal inequality is violated when $v>1/\sqrt{2}$, with the reference behavior reaching the bilocal boundary at $v_{\mathrm{ef}}=v=1/\sqrt{2}$. This provides a natural reference point for studying how the amount of certifiable randomness changes as the network moves from the bilocal region into the nonbilocal regime.

An additional challenge in network scenarios is that the topology determines how Eve may obtain information from the independent sources. Unlike the standard bipartite setting, there is no unique way to distribute the adversary's quantum side information while respecting the source structure. We therefore consider two adversarial models, the double-eavesdropper (DE) and strong-eavesdropper (SE) scenarios~\cite{Minati2026}, illustrated in Figs.~\ref{fig:de_dag} and~\ref{fig:se_dag}. They differ in the extent to which Eve can combine information originating from the two sources.

In the DE model, each source distributes an additional system to a separate eavesdropper. The extended state therefore retains the product structure
\begin{equation}
 \rho_{ABCE_1E_2}
 =\rho_{AB_1E_1}\otimes\rho_{B_2CE_2},
\label{eq:bilocal_extension}
\end{equation}
where $E_1$ and $E_2$ are the systems held by the two eavesdroppers. Each eavesdropper can access the information associated with one source, but they cannot communicate or perform joint quantum operations. Their measurement effects consequently factorize as $E_{e_1|xz}\otimes F_{e_2|xz}$. After learning the publicly announced inputs, the first eavesdropper attempts to guess Alice's outcome $a$, while the second attempts to guess Charlie's outcome $c$. This model thus preserves the independence of the adversarial information associated with the two sources.

The SE model allows Eve to combine information originating from both sources through the central station. In particular, an input-independent channel $\mathcal V_\Lambda$ acts jointly on the systems $B_1B_2E_1E_2$ and distributes outputs to Bob and Eve. The resulting state can be written as
\begin{equation}
 \sigma_{ABCE}
 =(\operatorname{id}_{AC}\otimes\mathcal V_\Lambda)
 \bigl(\rho_{AB_1E_1}\otimes\rho_{B_2CE_2}\bigr),
\label{eq:bilocal_se}
\end{equation}
where the channel may include ancillary systems. The crucial point is that the source preparations remain independent before entering the central operation, even though Eve is now allowed to process information from both sources jointly. Bob performs his measurement on the system delivered to him, while Eve can perform a joint POVM $E_{e|xz}$ on her output after learning the inputs. The DE model is recovered as a special case by choosing a trivial central operation that relays the relevant systems and restricting Eve's measurement to a product form.

The two models therefore represent different assumptions about the adversary's access to the network. Since every attack available in the DE scenario is also contained in the more general SE scenario, their exact optimal guessing probabilities, for the same observed-data constraints, satisfy
\begin{equation}
 p_{\mathrm{guess}}^{\star,\mathrm{DE}}
 \leq p_{\mathrm{guess}}^{\star,\mathrm{SE}}.
\label{eq:bilocal_order}
\end{equation}
Equivalently, the more powerful adversary cannot be assigned a higher certified min-entropy. This ordering provides a useful reference when comparing the variational and SDP bounds obtained under the two assumptions.

Our randomness-generation task concerns the pair of outer outcomes $(a,c)$ for a fixed choice of Alice's and Charlie's inputs $(x^\star, z^\star)$, whereas Bob's outcome is not part of the string to be guessed and is therefore marginalized in the guessing objective. The corresponding guessing probabilities are
\begin{equation}
\begin{aligned}
p_{\mathrm{guess}}^{\mathrm{DE}}(\boldsymbol\theta)
&=\sum_{a,b,c}
p_{\boldsymbol\theta}(abc,e_1=a,e_2=c|x^\star z^\star),\\
p_{\mathrm{guess}}^{\mathrm{SE}}(\boldsymbol\theta)
&=\sum_{a,b,c}
p_{\boldsymbol\theta}(abc,(e_1,e_2)=(a,c)|x^\star z^\star).
\end{aligned}
\label{eq:bilocal_guess}
\end{equation}
In the DE expression, the two guesses arise from separate measurements on $E_1$ and $E_2$. In the SE expression, the pair $(e_1,e_2)$ is produced by a joint measurement on Eve's combined quantum register. In both cases, the summation over Bob's outcome reflects the fact that only the outer outputs contribute to the generation string.

The parameterized circuits used to search for these adversarial strategies are illustrated in Figs.~\ref{fig:de_circuit} and~\ref{fig:se_circuit}. Their architecture enforces the independence of the two sources by construction: source preparations are implemented by two independent unitaries, $U_\Gamma(\boldsymbol{\theta}_\Gamma)$ and $U_\Delta(\boldsymbol{\theta}_\Delta)$, acting on disjoint sets of registers initialized in a product state. Specifically, $U_\Gamma$ prepares the systems distributed to Alice and Bob along with the first Eve ancilla, while $U_\Delta$ prepares the systems distributed to Bob and Charlie along with the second Eve ancilla. Because the preparation circuits act on disjoint registers, source independence is guaranteed without requiring additional optimization constraints.

Alice's and Charlie's measurement settings are implemented via local unitaries $U_A(x,\boldsymbol{\theta}_A)$ and $U_C(z,\boldsymbol{\theta}_C)$, respectively. In both models, Bob performs a unitary $U_B(\boldsymbol{\theta}_B)$. The distinction between the two adversarial models lies in the structure and placement of Eve's operations. In the DE circuit (Fig.~\ref{fig:de_circuit}), the two eavesdroppers act independently on their respective ancillas via local unitaries $U_{E_1}(x,\boldsymbol{\theta}_{E_1})$ and $U_{E_2}(z,\boldsymbol{\theta}_{E_2})$, without interacting with Bob's systems. In the SE circuit (Fig.~\ref{fig:se_circuit}), Eve instead applies a single joint unitary $U_E(x,z,\boldsymbol{\theta}_E)$ across both her ancillary registers and Bob's registers prior to Bob's unitary, enabling coherent processing of the information from both sources before Bob's measurement is performed.

Importantly, this flexibility in choosing the circuit architecture (DE or SE e.g.) is also a useful feature of our variational approach. By changing which registers are accessible to Eve and which joint operations she can perform, we can explicitly investigate different levels of adversarial capabilities while keeping the source preparation and observed-data constraints fixed. This provides a direct way of comparing physically distinct eavesdropping scenarios and identifying how additional access to quantum information affects the achievable guessing probability. Such a constructive exploration of different adversarial connectivities is not as straightforward within the scalar-extension SDP approach, which relaxes the underlying quantum strategies and does not explicitly construct the corresponding attacks. Thus, although a more general circuit may be needed to capture the full SE model, the ability to tailor the ansatz to different assumptions about Eve is itself an important advantage of the variational framework.

\begin{figure}[t!]
    \centering
    \includegraphics[width=0.9\linewidth]{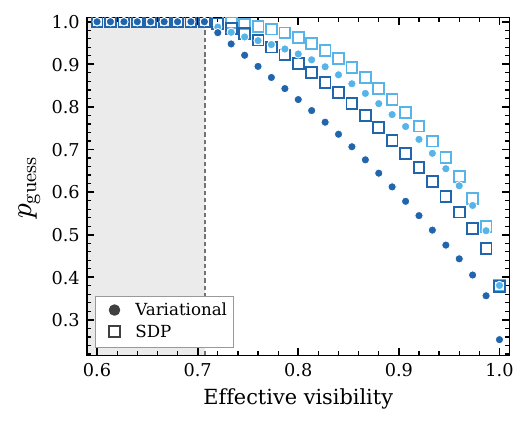}
    \caption{\textbf{Bilocal guessing probabilities evaluated at $v_{\mathrm{ef}}=v$.} Guessing probability of the output pair $(a,c)$ of Alice and Charlie for the fixed input $(x,z)=(0,0)$, under the double Eve (DE, dark blue) and strong Eve (SE, light blue) models. In DE, Eve measures the purifications of the two sources separately; in SE, she performs a joint measurement on both. Squares are upper bounds from the level-4 NPA relaxation (SDP); the remaining markers are variational lower bounds achieved by the parameterized quantum circuits, with the full target distribution imposed. The true guessing probability lies between the two.}
    \label{fig:bilocal_results}
\end{figure}

Second, to represent source states using pure-state circuit simulations, we include one ancillary qubit per source in Eve's register: $E_1$ for source $\Gamma$ and $E_2$ for source $\Delta$. A single ancillary qubit is sufficient to purify a two-qubit source state of rank at most two. However, the noisy Bell states $\rho_v$ are generically full rank for $v<1$ and therefore require an ancillary system of dimension four, corresponding to two qubits per source, for an exact purification. The present one-ancilla architecture consequently explores a restricted family of source extensions. This does not invalidate an attack that reproduces the imposed observed statistics, but it limits the range of physical purifications and adversarial strategies that can be identified by the variational optimization. Increasing the ancilla dimension would provide a more expressive parametrization at a higher computational cost. 

Figure~\ref{fig:bilocal_results} compares the variational attacks with the corresponding SDP outer bounds for the DE (dark blue) and SE (light blue) scenarios in the fixed setting $(x=1,z=4)$. Below the bilocal threshold $v=1/\sqrt2$ (shaded grey area), a deterministic assignment allows Eve to predict both outer outcomes perfectly, and both guessing probabilities reach one. In this regime, no randomness can be certified from the considered correlations. Above the threshold, the comparison between the two adversarial models becomes more interesting: the greater access available to Eve in the SE scenario can increase her optimal guessing probability and consequently reduce the amount of certifiable randomness. The minimal attained values were $p_{guess} = 0.2537$ (dark blue) and $p_{guess} = 0.3809$ (light blue), while the final SDP values of $p_{guess} = 0.3785$ (dark blue) and $p_{guess} = 0.3811$ (light blue).

As in the previous scenarios, the variational (circles) and SDP (squares) markers should be interpreted as lower and upper bounds, respectively, on the optimal guessing probabilities. The separation between them can arise from limitations of the variational ansatz and optimization procedure, but also from the looseness of the SDP relaxation. In particular, the scalar-extension method used to construct the SDP bounds is known to provide relatively loose bounds in network scenarios \cite{Renou_2026bi}, limiting the tightness that can be achieved even at higher computational cost. Despite these limitations, the results establish a clear separation between the two adversarial models. In particular, the SE variational lower bound on the guessing probability exceeds the DE SDP upper bound, $p_{\mathrm{guess}}^{\mathrm{SE,LB}} \geq p_{\mathrm{guess}}^{\mathrm{DE,UB}}$, which conclusively demonstrates that the DE model allows strictly more randomness to be certified than the SE model. This separation is particularly significant because it is established despite the limitations of both the variational ansatz and the scalar-extension relaxation. The bilocal scenario thus illustrates how source independence and assumptions about adversarial access can have a decisive impact on randomness certification.

We next investigate how these ideas extend to the triangle network, where the independent sources connect all three parties without a distinguished central node.

\subsection{Triangle scenario: Randomness Under a Restricted Source Attack}
\label{sec:triangle_main}
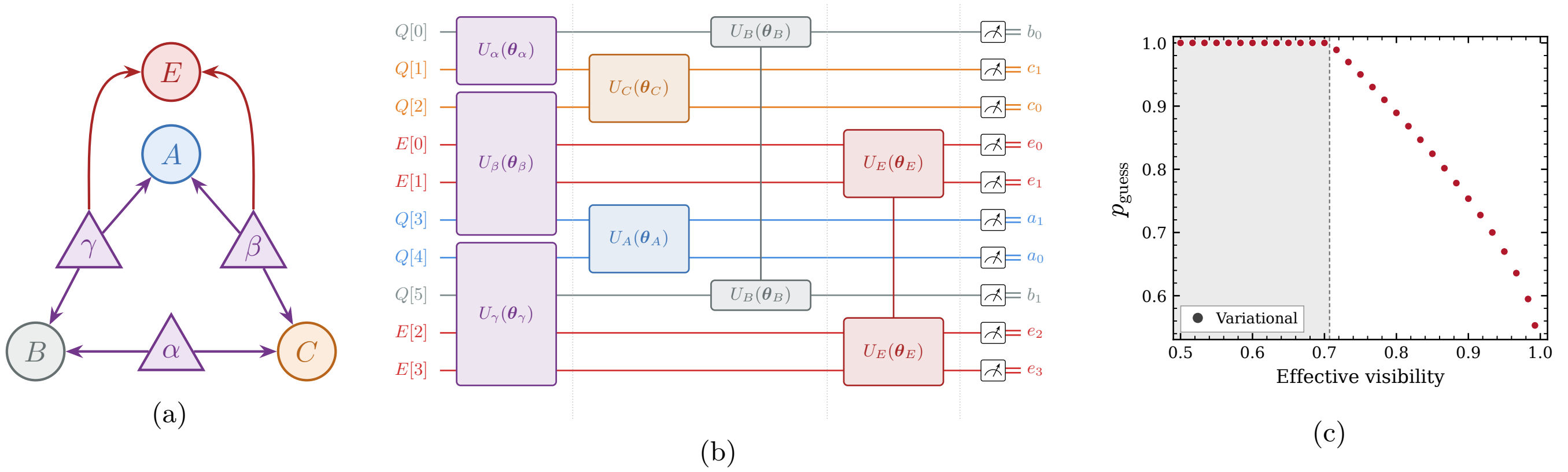
\begin{figure*}[tbp]
    \centering
    \begin{subfigure}[c]{0.22\textwidth}
        \centering
        \begin{tikzpicture}[
            scale=0.94,
            every node/.style={transform shape},
            outnodeA/.style={circle, draw=dagblue!80!black, fill=dagblue!15, thick, minimum size=7mm, inner sep=0pt, font=\normalsize\bfseries, text=dagblue!80!black},
            outnodeB/.style={circle, draw=daggray!80!black, fill=daggray!15, thick, minimum size=7mm, inner sep=0pt, font=\normalsize\bfseries, text=daggray!80!black},
            outnodeC/.style={circle, draw=dagorange!80!black, fill=dagorange!15, thick, minimum size=7mm, inner sep=0pt, font=\normalsize\bfseries, text=dagorange!80!black},
            sourcenode/.style={regular polygon, regular polygon sides=3, draw=dagpurple!80!black, fill=dagpurple!15, thick, minimum size=9mm, inner sep=0pt, font=\normalsize\bfseries, text=dagpurple!80!black},
            evenode/.style={circle, draw=eveline!80!black, fill=eveline!15, thick, minimum size=7mm, inner sep=0pt, font=\normalsize\bfseries, text=eveline!80!black},
            arrow/.style={-{Stealth[length=2mm, width=1.5mm]}, thick}
        ]
        \node[outnodeA] (A) at (0,1.8) {$A$};
        \node[outnodeB] (B) at (-1.65,-0.6) {$B$};
        \node[outnodeC] (C) at (1.65,-0.6) {$C$};
        
        \node[sourcenode] (g) at (-1,0.65) {$\gamma$};
        \node[sourcenode] (b) at (1,0.65) {$\beta$};
        \node[sourcenode] (a) at (0,-0.6) {$\alpha$};
        
        \node[evenode] (E) at (0,2.8) {$E$};
        
        \draw[arrow, dagpurple!80!black] (g)--(A);
        \draw[arrow, dagpurple!80!black] (g)--(B);
        \draw[arrow, dagpurple!80!black] (b)--(A);
        \draw[arrow, dagpurple!80!black] (b)--(C);
        \draw[arrow, dagpurple!80!black] (a)--(B);
        \draw[arrow, dagpurple!80!black] (a)--(C);
        
        \draw[arrow, eveline!80!black] (g.north) to[out=90,in=180] (E.west);
        \draw[arrow, eveline!80!black] (b.north) to[out=90,in=0] (E.east);
        \end{tikzpicture}
        \subcaption{}
        \label{fig:triangle_dag}
    \end{subfigure}
    \hfill
    \begin{subfigure}[c]{0.43\textwidth}
        \centering
        \resizebox{\linewidth}{!}{
        \begin{tikzpicture}[x=1cm,y=1cm]
         \def\d{0.68}
         \def\yBa{0}
         \def\yCa{-\d}
         \def\yCb{-2*\d}
         \def\yEbA{-3*\d}
         \def\yEbB{-4*\d}
         \def\yAb{-5*\d}
         \def\yAg{-6*\d}
         \def\yBg{-7*\d}
         \def\yEgA{-8*\d}
         \def\yEgB{-9*\d}
         
         \node[anchor=east,text=daggray] at (-0.1,{\yBa}) {$Q[0]$};
         \node[anchor=east,text=dagorange] at (-0.1,{\yCa}) {$Q[1]$};
         \node[anchor=east,text=dagorange] at (-0.1,{\yCb}) {$Q[2]$};
         \node[anchor=east,text=eveline] at (-0.1,{\yEbA}) {$E[0]$};
         \node[anchor=east,text=eveline] at (-0.1,{\yEbB}) {$E[1]$};
         \node[anchor=east,text=dagblue] at (-0.1,{\yAb}) {$Q[3]$};
         \node[anchor=east,text=dagblue] at (-0.1,{\yAg}) {$Q[4]$};
         \node[anchor=east,text=daggray] at (-0.1,{\yBg}) {$Q[5]$};
         \node[anchor=east,text=eveline] at (-0.1,{\yEgA}) {$E[2]$};
         \node[anchor=east,text=eveline] at (-0.1,{\yEgB}) {$E[3]$};
         
         \draw[daggray, thick] (0,{\yBa}) -- (10.0,{\yBa});
         \draw[dagorange, thick] (0,{\yCa}) -- (10.0,{\yCa});
         \draw[dagorange, thick] (0,{\yCb}) -- (10.0,{\yCb});
         \draw[eveline, thick] (0,{\yEbA}) -- (10.0,{\yEbA});
         \draw[eveline, thick] (0,{\yEbB}) -- (10.0,{\yEbB});
         \draw[dagblue, thick] (0,{\yAb}) -- (10.0,{\yAb});
         \draw[dagblue, thick] (0,{\yAg}) -- (10.0,{\yAg});
         \draw[daggray, thick] (0,{\yBg}) -- (10.0,{\yBg});
         \draw[eveline, thick] (0,{\yEgA}) -- (10.0,{\yEgA});
         \draw[eveline, thick] (0,{\yEgB}) -- (10.0,{\yEgB});
         
         \draw[daggray, thick, double, double distance=1.5pt] (10.0,{\yBa}) -- (10.5,{\yBa});
         \draw[dagorange, thick, double, double distance=1.5pt] (10.0,{\yCa}) -- (10.5,{\yCa});
         \draw[dagorange, thick, double, double distance=1.5pt] (10.0,{\yCb}) -- (10.5,{\yCb});
         \draw[eveline, thick, double, double distance=1.5pt] (10.0,{\yEbA}) -- (10.5,{\yEbA});
         \draw[eveline, thick, double, double distance=1.5pt] (10.0,{\yEbB}) -- (10.5,{\yEbB});
         \draw[dagblue, thick, double, double distance=1.5pt] (10.0,{\yAb}) -- (10.5,{\yAb});
         \draw[dagblue, thick, double, double distance=1.5pt] (10.0,{\yAg}) -- (10.5,{\yAg});
         \draw[daggray, thick, double, double distance=1.5pt] (10.0,{\yBg}) -- (10.5,{\yBg});
         \draw[eveline, thick, double, double distance=1.5pt] (10.0,{\yEgA}) -- (10.5,{\yEgA});
         \draw[eveline, thick, double, double distance=1.5pt] (10.0,{\yEgB}) -- (10.5,{\yEgB});
         
         \gbox{1.2}{\yBa}{\yCa}{1.8}{\textcolor{dagpurple!80!black}{$U_{\alpha}(\boldsymbol{\theta}_\alpha)$}}{dagpurple!80!black}
         \gbox{1.2}{\yCb}{\yAb}{1.8}{\textcolor{dagpurple!80!black}{$U_{\beta}(\boldsymbol{\theta}_\beta)$}}{dagpurple!80!black}
         \gbox{1.2}{\yAg}{\yEgB}{1.8}{\textcolor{dagpurple!80!black}{$U_{\gamma}(\boldsymbol{\theta}_\gamma)$}}{dagpurple!80!black}
         \sep{2.4}{0.5}{-7.0}
         
         \gbox{3.6}{\yCa}{\yCb}{1.8}{\textcolor{dagorange!80!black}{$U_C(\boldsymbol{\theta}_C)$}}{dagorange!80!black}
         \gbox{3.6}{\yAb}{\yAg}{1.8}{\textcolor{dagblue!80!black}{$U_A(\boldsymbol{\theta}_A)$}}{dagblue!80!black}
         
         \draw[daggray!80!black,thick] (5.8,{\yBa})--(5.8,{\yBg});
         \gbox{5.8}{\yBa}{\yBa}{1.8}{\textcolor{daggray!80!black}{$U_B(\boldsymbol{\theta}_B)$}}{daggray!80!black}
         \gbox{5.8}{\yBg}{\yBg}{1.8}{\textcolor{daggray!80!black}{$U_B(\boldsymbol{\theta}_B)$}}{daggray!80!black}
         \sep{7.0}{0.5}{-7.0}
         
         \draw[eveline!80!black,thick] (8.2,{\yEbA})--(8.2,{\yEgB});
         \gbox{8.2}{\yEbA}{\yEbB}{1.8}{\textcolor{eveline!80!black}{$U_E(\boldsymbol{\theta}_E)$}}{eveline!80!black}
         \gbox{8.2}{\yEgA}{\yEgB}{1.8}{\textcolor{eveline!80!black}{$U_E(\boldsymbol{\theta}_E)$}}{eveline!80!black}
         \sep{9.4}{0.5}{-7.0}
         
         \foreach \y in {\yBa,\yCa,\yCb,\yEbA,\yEbB,\yAb,\yAg,\yBg,\yEgA,\yEgB} {\meas{10.0}{\y}}
         \node[anchor=west,text=daggray] at (10.5,{\yBa}) {$b_0$};
         \node[anchor=west,text=dagorange] at (10.5,{\yCa}) {$c_1$};
         \node[anchor=west,text=dagorange] at (10.5,{\yCb}) {$c_0$};
         \node[anchor=west,text=eveline] at (10.5,{\yEbA}) {$e_0$};
         \node[anchor=west,text=eveline] at (10.5,{\yEbB}) {$e_1$};
         \node[anchor=west,text=dagblue] at (10.5,{\yAb}) {$a_1$};
         \node[anchor=west,text=dagblue] at (10.5,{\yAg}) {$a_0$};
         \node[anchor=west,text=daggray] at (10.5,{\yBg}) {$b_1$};
         \node[anchor=west,text=eveline] at (10.5,{\yEgA}) {$e_2$};
         \node[anchor=west,text=eveline] at (10.5,{\yEgB}) {$e_3$};
        \end{tikzpicture}
        }
        \subcaption{}
        \label{fig:triangle_circuit}
    \end{subfigure}
    \hfill
    \begin{subfigure}[c]{0.30\textwidth}
        \centering
        \includegraphics[width=\linewidth]{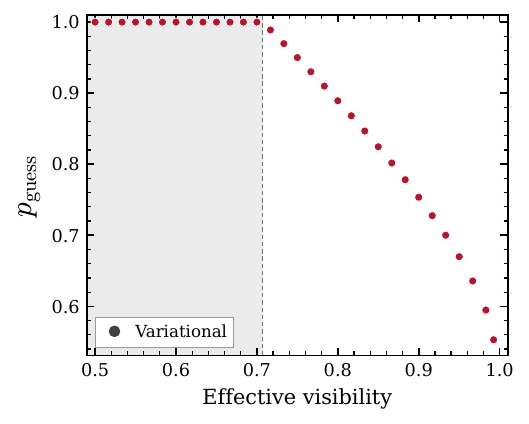}
        \subcaption{}
        \label{fig:friz_result}
    \end{subfigure}
    \caption{\textbf{Restricted triangle attack architecture and results.} \textbf{(a)} Directed acyclic graph (DAG) representing the triangle network, where parties $A$, $B$, and $C$ are connected by bipartite sources $\alpha$, $\beta$, and $\gamma$. The eavesdropper $E$ restricts their attack to intercepting sources $\beta$ and $\gamma$. \textbf{(b)} Variational quantum circuit implementing the restricted attack. Source unitaries generate states distributed to the honest parties and Eve. While the circuit includes measurements for all four of Eve's registers ($e_0, e_1, e_2, e_3$), the joint guessing probability is evaluated solely using $(e_0, e_1)$ to guess Alice's outcomes $(a_0, a_1)$. \textbf{(c)} Optimization results showing the variational lower bound for the joint guessing probability.}
    \label{fig:triangle_full}
\end{figure*}

We now turn to the triangle network, which provides a particularly interesting setting for randomness certification because it involves three independent sources but no external measurement inputs. As illustrated in Fig.~\ref{fig:triangle_dag}, three sources $\alpha$, $\beta$, and $\gamma$ connect the parties pairwise along $BC$, $CA$, and $AB$, respectively. Each party receives one system from each neighboring source and performs a fixed joint measurement, producing a classical output. Despite the absence of external inputs, the network can exhibit nonclassical correlations that cannot be reproduced by classical models with three independent hidden variables.

To model a general adversarial extension of the network, we allow Eve to receive an additional system from two of the sources. The resulting state retains the independence of the three preparations and takes the form
\begin{equation}
\begin{aligned}
 \rho_{ABCE}={}&\rho_{B_\alpha C_\alpha}
 \otimes\rho_{C_\beta A_\beta E_\beta}\\
 &\otimes\rho_{A_\gamma B_\gamma E_\gamma},
\end{aligned}
\label{eq:triangle_state}
\end{equation}
where $A=A_\beta A_\gamma$, $B=B_\gamma B_\alpha$, $C=C_\alpha C_\beta$, and $E= E_\beta E_\gamma$. Each party's measurement acts jointly on the two systems it receives. The resulting behavior is
\begin{equation}
 p(a,b,c,e)=\tr\!\left[\rho_{ABCE}
 (A_a\otimes B_b\otimes C_c\otimes E_e)\right].
\label{eq:triangle_behavior}
\end{equation}
Local ancillary systems may also be included in the parties' measurements, provided that they are initialized independently of the sources. The central difficulty is that the independence constraints must be respected not only by the honest preparations but also by any adversarial extension.

As a benchmark, we start by considering the Fritz construction \cite{fritz2012beyond}, which embeds a CHSH test into the correlations of three independent sources~\cite{fritz2012beyond}. The key idea is to use two sources to distribute perfectly correlated classical bits that effectively determine the measurement settings of the third, entangled source. More precisely, source $\alpha$ distributes the bit $b_0=c_1$, while source $\beta$ distributes the bit $a_1=c_0$. These two bits are generated independently and select the measurements performed on the systems distributed by source $\gamma$, which is responsible for the remaining Bell-type correlations between Alice and Bob. The resulting target behavior is
\begin{equation}
 p_{\mathrm F}(a,b,c)=\frac14\delta_{a_1,c_0}\delta_{b_0,c_1}
 p_{\mathrm{Bell}}(a_0,b_1|a_1,b_0).
\label{eq:fritz_distribution}
\end{equation}
Here, Alice's and Bob's outputs are $a=(a_0,a_1)$ and $b=(b_0,b_1)$, respectively, while Charlie's output is $c=(c_0,c_1)$. The conditional Bell distribution is chosen as
\begin{equation}
 p_{\mathrm{Bell}}^{(v)}(a_0,b_1|a_1,b_0)
 =\frac14\left[1+\frac{v}{\sqrt2}(-1)^{a_0+b_1+a_1b_0}\right],
\label{eq:fritz_noisy_bell}
\end{equation}
where $v$ denotes the visibility of the embedded quantum correlations.

The resulting CHSH value is $S=2\sqrt2v$, with a local bound of $2$ and a quantum maximum of $2\sqrt2$. Thus, the critical visibility is $v^\star=1/\sqrt2$. 

We use this construction to investigate how well Eve can predict Alice's two-bit output $a=(a_0,a_1)$. Unlike the previous Bell and bilocal scenarios, the triangle network has no externally announced measurement settings. Eve's information must therefore come entirely from the quantum systems distributed by the sources and any subsequent public communication. In particular, the outputs of the other parties are not publicly revealed. This is relevant because the relation $a_1=c_0$ means that announcing Charlie's output would immediately reveal Alice's bit $a_1$, substantially changing the cryptographic task.

The variational architecture considered here is deliberately restricted to an adversary with access to sources $\beta$ and $\gamma$, but not source $\alpha$. The corresponding causal structure and quantum circuit are illustrated in Figs.~\ref{fig:triangle_dag} and~\ref{fig:triangle_circuit}, respectively. The three sources are represented by independent unitaries $U_\alpha(\boldsymbol{\theta}_\alpha)$, $U_\beta(\boldsymbol{\theta}_\beta)$, and $U_\gamma(\boldsymbol{\theta}_\gamma)$, each acting on disjoint registers initialized in a product state. This construction enforces source independence by design. Source $\alpha$ prepares the two systems distributed to Bob and Charlie, without an extension to Eve. Sources $\beta$ and $\gamma$, on the other hand, each distribute subsystems to two legitimate parties and an ancillary subsystem to Eve. Specifically, $U_\beta$ and $U_\gamma$ each act jointly on the two partitions delivered to the corresponding parties and the ancillary partition forming Eve's extension.

After the source preparations, the parties perform their local joint measurements through unitaries $U_A(\boldsymbol{\theta}_A)$, $U_B(\boldsymbol{\theta}_B)$, and $U_C(\boldsymbol{\theta}_C)$, followed by computational-basis measurements. These operations generate the two-bit outputs $a$, $b$, and $c$. In particular, Alice's measurement acts jointly on the systems received from sources $\beta$ and $\gamma$, while Bob and Charlie similarly combine the systems from their respective neighboring sources.

Eve collects the four ancillary qubits originating from sources $\beta$ and $\gamma$ and processes them jointly using a parameterized unitary $U_E(\boldsymbol{\theta}_E)$. A computational-basis measurement of her four output registers produces a classical string $e=(e_0,e_1,e_2,e_3)$. Our objective is to maximize the probability that the first two bits of this string correctly reproduce Alice's output, namely $(e_0,e_1)=(a_0,a_1)$. The remaining two registers serve to purify the two states used in the guessing task and are traced out at the end.

The optimization is subject to a particularly stringent constraint: the complete behavior of the three legitimate parties must reproduce the target Fritz distribution in Eq.~\eqref{eq:fritz_distribution}. The optimization can be expressed as
\begin{equation}
\begin{aligned}
p_{\mathrm{guess}}^{(\beta\gamma)}(\boldsymbol{\theta})
&=\sum_{a,b,c,e}p_{\boldsymbol{\theta}}(abc,e)
\delta_{e_0,a_0}\delta_{e_1,a_1},\\
\text{subject to}\qquad
p_{\boldsymbol{\theta}}(abc)&=p_{\mathrm F}(a,b,c).
\end{aligned}
\label{eq:triangle_guess}
\end{equation}
As in the previous scenarios, the equality is imposed within the numerical feasibility tolerance of the optimization.

An important aspect of this attack is the distinction between Eve's information about the two bits of Alice's output. Since source $\beta$ distributes the systems responsible for the copying relation $a_1=c_0$, its extension can provide Eve with information about $a_1$. However, this does not imply that she can predict $a_0$, which is associated with the Bell-type correlations generated by source $\gamma$. Moreover, the quantity optimized in Eq.~\eqref{eq:triangle_guess} concerns the joint probability of correctly guessing the entire pair $(a_0,a_1)$. It does not, by itself, determine the optimal guessing probability or the conditional min-entropy associated with either bit individually. Such conclusions would require separate optimization tasks with appropriately defined guessing objectives.

The results in Fig.~\ref{fig:friz_result} should therefore be interpreted within this restricted adversarial model. In particular, because Eve receives no extension of source $\alpha$, the optimization does not explore arbitrary attacks on all three independent sources. The optimized circuit supplies an explicit, physically realizable attack and an achievable guessing probability, rather than an upper bound on Eve's optimal guessing probability. Consequently, it establishes a lower bound on the optimal guessing probability within the more general adversarial setting and an upper bound on the corresponding min-entropy. It does not establish the optimal attack or, by itself, certify a minimum amount of randomness against arbitrary extensions of the triangle network. Nevertheless, this example illustrates how variational circuits can be tailored to specific adversarial assumptions in complex networks, providing explicit attacks while preserving the independence of the underlying sources. An interesting feature of this construction is that the optimal guessing probability reaches unity precisely at the visibility $v^\star=1/\sqrt{2}$ where the Fritz distribution enters the classical triangle set. The minimal $p_{\text{guess}}$ obtained at $v=1$ was $p_{\text{guess}} = 0.5530$.

Renou et al.~\cite{renou2019genuine} introduced a family of triangle correlations in which all three sources distribute entangled pairs and each party performs the same fixed measurement. The sources $\alpha$, $\beta$, and $\gamma$ independently prepare the Bell state $|\Phi^+\rangle=(|00\rangle+|11\rangle)/\sqrt{2}$ on the edges $BC$, $CA$, and $AB$, respectively. Writing $i$, $j$, and $k$ for the computational-basis indices of these three pairs, the six-qubit state can be grouped by party as
\begin{equation}
    |\Psi_\triangle\rangle
    = \frac{1}{\sqrt{8}}
      \sum_{i,j,k=0}^{1}
      |jk\rangle_A |ki\rangle_B |ij\rangle_C .
    \label{eq:renou_triangle_state}
\end{equation}

Each party measures its two qubits in the orthonormal basis
\begin{equation}
\begin{aligned}
    |\uparrow\rangle &= |01\rangle, &
    |\downarrow\rangle &= |10\rangle, \\
    |\chi_0\rangle &= u|00\rangle+w|11\rangle, &
    |\chi_1\rangle &= w|00\rangle-u|11\rangle ,
\end{aligned}
\label{eq:renou_triangle_basis}
\end{equation}
where $1/\sqrt{2}\leq u\leq 1$ and $w=\sqrt{1-u^2}$.
Thus $u$ sets the local measurement basis, while the three source states remain fixed. Each party records one of four outcomes, which can be encoded in two bits. For $a,b,c\in\{\uparrow,\downarrow,\chi_0,\chi_1\}$, the target distribution is
\begin{equation}
    p_{\mathrm R}(a,b,c\,|\,u)
    = \frac{1}{8}
      \left|
      \sum_{i,j,k=0}^{1}
      \langle a|jk\rangle
      \langle b|ki\rangle
      \langle c|ij\rangle
      \right|^2 .
    \label{eq:renou_triangle_distribution}
\end{equation}

\begin{figure}[t!]
    \centering
    \includegraphics[width=0.9\linewidth]{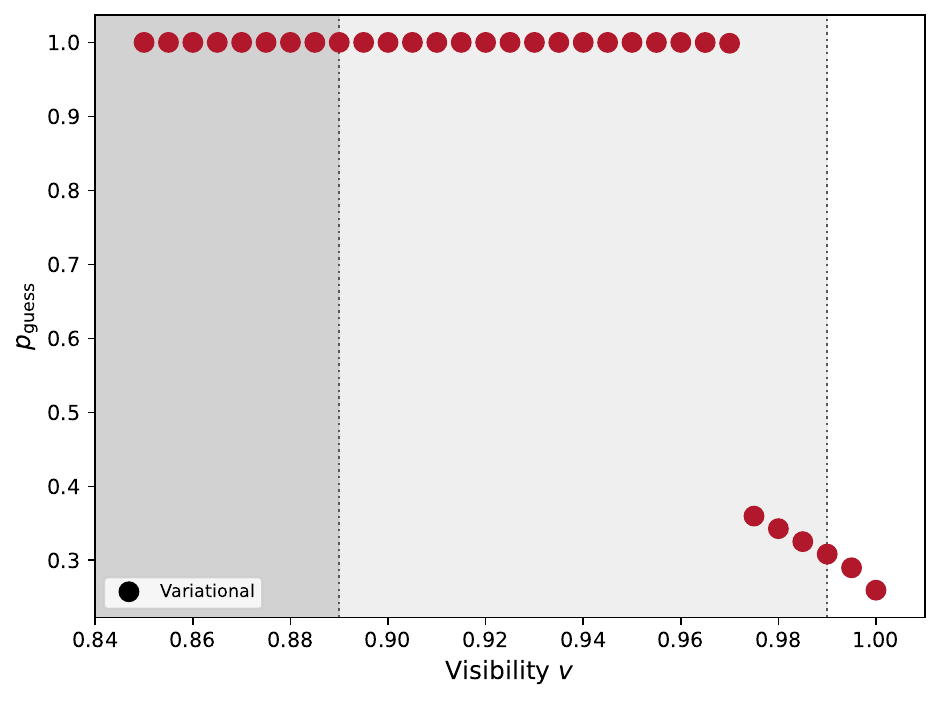}
    \caption{\textbf{Renou triangle, $u^2=0.85$.} Guessing probability of Alice's four-valued output when Eve attacks the two sources feeding Alice, as a function of the visibility $v$. Dots are variational lower bounds on $p_{\mathrm{guess}}$, with the full target distribution. Shaded regions mark where trilocal (classical) models of the target have been reported: dark gray, $v\lesssim 0.89$, from the neural-network oracle of     \cite{krivachy2020neural}; light gray, extending to $v\lesssim 0.99$, as argued in \cite{girardin2026versatile}. In a trilocal model Alice's output is a function of $\beta$ and $\gamma$ alone, so $p_{\mathrm{guess}}=1$ wherever such a model exists. Our variational attack attains $p_{\mathrm{guess}}=1$ up to $v\approx 0.97$, between the two estimates.}
    \label{fig:renou_results}
\end{figure}

The joint measurement preserves coherence between the $|00\rangle$ and $|11\rangle$ components. For example, when all three parties obtain $\chi_0$, only the terms $i=j=k=0$ and $i=j=k=1$ contribute, giving $p_{\mathrm R}(\chi_0,\chi_0,\chi_0\,|\,u)=(u^3+w^3)^2/8$.
Renou et al.~\cite{renou2019genuine} proved that the full distribution admits no classical triangle model with three independent sources for $u_\ast^2<u^2<1$, where $u_\ast^2\simeq 0.785$. Kriv\'achy et al.~\cite{krivachy2020neural} subsequently used this family to test neural-network searches for classical triangle models.

To probe the robustness of this nonclassicality, each source distributes the noisy Bell state $\rho_v=v\,\ketbra{\Phi^+}+(1-v)\,\iden/4$, while the measurement in Eq.~\eqref{eq:renou_triangle_basis} is kept fixed at $u^2=0.85$; the distribution in Eq.~\eqref{eq:renou_triangle_distribution} is recovered at $v=1$. Eve holds extensions of sources $\beta$ and $\gamma$, the two sources feeding Alice, and attempts to guess Alice's four-valued output, while the circuit is required to reproduce the full noisy target distribution. Figure~\ref{fig:renou_results} shows the resulting variational lower bounds. The attack reaches $p_{\mathrm{guess}}=1$ at every sampled visibility up to $v\approx0.97$, the last point at which a perfect-guessing attack was found. At the next sampled point, $v=0.978$, the best attack already gives $p_{\mathrm{guess}}\approx 0.37$, so the departure from unity is resolved only to within this interval. Since every feasible circuit is an explicit attack, the values $p_{\mathrm{guess}}=1$ hold up to the numerical feasibility tolerance: for $v\lesssim0.97$, no randomness can be certified from Alice's output against an adversary with access to $\beta$ and $\gamma$, irrespective of whether the target distribution is trilocal.

Above $v\approx0.97$, the variational values $p_{\mathrm{guess}}<1$ are still lower bounds and certify neither randomness nor nonclassicality. The drop from unity may come from the optimizer, or from the fixed source and ancilla registers of the ansatz being unable to represent a perfect-guessing attack. Figure~\ref{fig:renou_results} also shows two neural-network estimates of the trilocal region: Ref.~\cite{krivachy2020neural} found trilocal models up to $v\approx0.89$ (dark gray), and Ref.~\cite{girardin2026versatile} argues that they exist up to $v\approx0.99$ (light gray). Those methods search directly for a classical model of the target, whereas our circuits search for quantum attacks on the sources. Trilocality implies $p_{\mathrm{guess}}^\star=1$, but the converse does not hold, so our results do not locate the trilocal boundary. They do show that perfect-guessing attacks persist for $0.89\lesssim v\lesssim0.97$, beyond the models found in Ref.~\cite{krivachy2020neural}, and that no randomness can be certified for Alice in that interval. If the estimate of Ref.~\cite{girardin2026versatile} holds, the values below one for $0.97\lesssim v\lesssim0.99$ instead reflect limitations of the ansatz or the optimizer. %Resolving this window requires an upper bound on $p_{\mathrm{guess}}^\star$, e.g.\ from quantum inflation~\cite{wolfe2021quantum}.

As a final comment, whenever the distribution admits a classical triangle model, Alice's output can be represented as a deterministic function of the hidden variables distributed by sources $\beta$ and $\gamma$. An eavesdropper with access to extensions of these two sources can therefore reproduce Alice's output perfectly, yielding $p_{\mathrm{guess}}^\star=1$. Conversely, establishing that the optimal guessing probability is strictly smaller than one rules out any classical triangle model and thus provides an operational criterion for certifying network nonclassicality. This connection also highlights how randomness certification can complement existing approaches to characterize classicality in quantum networks. In particular, Ref.~\cite{krivachy2020neural} uses classical neural networks to search for local response functions capable of reproducing a target distribution, providing a numerical method to identify classical models and investigate the boundary between classical and nonclassical correlations. Our approach explores the same problem from a complementary perspective: rather than searching directly for a classical explanation, we construct quantum adversarial extensions of the independent sources and investigate how much information Eve can extract while reproducing the observed behavior. The transition of the guessing probability away from unity therefore connects the nonclassicality of the network distribution to its usefulness for certifying randomness.

\section{Discussion}

Our work illustrates the potential of variational quantum optimization as a constructive complement to semidefinite programming methods and classical neural networks for nonclassicality and randomness certification. While SDP relaxations provide upper bounds on Eve's optimal guessing probability, feasible variational circuits identify explicit quantum attacks and achievable lower bounds. Their combination brackets the quantum optimum and can establish numerical optimality when the bounds agree. Beyond this complementarity, an important advantage of the variational approach is its flexibility in modeling the adversary. By changing the circuit architecture, we can accommodate different assumptions about Eve's access to the sources, her ability to combine quantum information, the operations available to her, and the outputs she seeks to guess. This allows us to investigate physically distinct adversarial scenarios within a common framework, something that cannot be totally or easily implemented with SDP relaxations. Moreover, demonstrating that the guessing probability of an eavesdropper is strictly less than one rules out a possible classical explanation and thus serves as an operational criterion for network nonclassicality, an alternative to neural-network approaches~\cite{canabarro2019machine,krivachy2020neural,girardin2026versatile} that search directly for classical explanations. 

The Bell benchmarks demonstrate the ability to recover known optimal guessing probabilities, while highlighting the importance of full-behavior constraints and correlations beyond the generation setting. In the prepare-and-measure scenario, the method extends naturally to dimension-bounded communication. The bilocal network provides a particularly clear illustration of the flexibility in modeling Eve: by comparing the DE and SE scenarios, we identify a strict separation between their optimal guessing probabilities, establishing that the DE assumptions permit strictly more randomness to be certified. This result also demonstrates how the variational framework can distinguish adversarial capabilities while explicitly preserving source independence. The triangle network reveals another interesting application: the connection between randomness certification and network nonclassicality. For the Fritz distribution \cite{fritz2012beyond}, the variational attack reaches unit guessing probability precisely at the visibility where the distribution becomes classical. For the distribution at \cite{renou2019genuine}, we recover an intermediate solution between those based on the neural-network approach of Refs.~\cite{krivachy2020neural,girardin2026versatile}. Whereas their method attempts to construct a classical explanation, ours investigates adversarial quantum extensions of the independent sources and the information they make available. 

Several directions for future work follow naturally from these results. An immediate extension is to apply the framework to other network structures, including the unrelated-confounders scenario \cite{lauand2023witnessing,lauand2025minimal}, and to investigate variations of the triangle network \cite{chaves2021causal,moreno2026bounding}. In particular, one could explore how the certified randomness changes when Eve has access to different subsets of the independent sources, or when she is allowed different forms of joint processing of the information they distribute. Another natural extension would be to consider scenarios with physical limitations such as dimension, energy or photon number constraints \cite{roch2025prepare,alves2026harnessing}. On the methodological side, more expressive circuit architectures, larger purification registers, and more general central operations could provide access to broader classes of adversarial strategies and help close the gaps between variational and SDP bounds. Combining these developments with finite-size security analysis would also bring the approach closer to practical randomness-generation protocols. More generally, the ability to tailor variational circuits to different network topologies and adversarial assumptions opens a promising route toward understanding and certifying randomness in increasingly complex quantum networks.

\begin{acknowledgments}
We thank the Financiadora de Estudos e Projetos - FINEP for its financial support (Grant No. 1699/24 IIF-FINEP and Grant No. 1202023-FUNPEC/FINEP/UFRN/FWI), he Coordenação de Aperfeiçoamento de Pessoal de Nível Superior - CAPES (grant number 001), the Simons Foundation (Grant No. 1023171, R.C.), the Brazilian National Council for Scientific and Technological Development (CNPq, Grants No.403181/2024-0, and 301687/2025-0), and a guest professorship from the Otto M\o nsted Foundation, the Danish National Research Foundation grant bigQ (DNRF 142) and EU Horizon Europe (QSNP, grant no. 10111404). We also thank the High-Performance Computing Center (NPAD) at UFRN for providing computational resources.
\end{acknowledgments}

\section*{Code Availability}
The code developed for this study will be made publicly available at \url{https://github.com/Diogo-h/variational-randomness} upon acceptance of the manuscript by the journal. During the peer-review process, the source code is available to the editors and reviewers upon reasonable request to the corresponding author.

\bibliography{apssamp}

\appendix

\section{SDP Relaxations and Support-Function Envelopes}
\label{app:sdp}

\label{subsec:lower_bound_SDP}

To obtain rigorous upper bounds on Eve's optimal guessing probability $p_{\mathrm{guess}}^\star(w)$, we use semidefinite programming (SDP) relaxations that represent quantum strategies through moment matrices rather than explicitly parameterizing the underlying quantum states and measurement operators~\cite{navascues2008convergent}. The central idea is to replace the search over physical quantum realizations by a larger set of matrices satisfying necessary conditions for quantum realizability. Optimizing over this enlarged set yields upper bounds on the guessing probability.

At hierarchy level $k$, we consider a set $\mathcal U_k$ of operator words of length at most $k$, constructed from products of measurement projectors associated with the legitimate parties and Eve. Every quantum realization generates a positive semidefinite moment matrix $\Gamma\succeq0$ whose entries are
\begin{equation}
\Gamma_{uv}=\operatorname{tr}\!\left(\rho\,u^\dagger v\right),
\qquad u,v\in\mathcal U_k,
\label{eq:moment_matrix}
\end{equation}
where $\rho$ is the joint quantum state. The entries of $\Gamma$ satisfy linear identities inherited from the measurement algebra, including the orthogonality and completeness relations of projective measurements and the commutation relations between operators associated with different parties~\cite{navascues2008convergent}. The operator-word set is chosen to contain all products required to represent the observed-data constraints and the guessing-probability objective.

For instance, let $\Pi_{a\vert x}$ denote the projector associated with the legitimate outcome $a$ for input $x$, and let $E_{e\vert x}$ denote Eve's projector corresponding to her guess $e$, conditioned on the publicly announced input. The guessing probability can then be expressed as a linear functional of the moment matrix,
\begin{equation}
G[\Gamma]=\sum_x\pi(x)\sum_a
\Gamma_{\Pi_{a\vert x},E_{a\vert x}},
\end{equation}
where $\pi(x)$ is the input distribution. Similarly, a linear witness constraint takes the form $W[\Gamma]\geq w$. Let $\mathcal R_k$ denote the set of positive semidefinite matrices satisfying the corresponding measurement-algebra identities and the normalization condition $\Gamma_{\mathbb{1},\mathbb{1}}=1$. The resulting SDP relaxation is
\begin{equation}
p_{\mathrm{guess},k}^{\mathrm{UB}}(w)
=
\max_{\Gamma\in\mathcal R_k}
\left\{G[\Gamma]\,:\,W[\Gamma]\geq w\right\}.
\label{eq:sdp_guessing}
\end{equation}
Because every physical quantum strategy gives rise to a feasible moment matrix, but not every matrix satisfying these relaxed conditions necessarily admits a physical quantum realization, the optimization in Eq.~\eqref{eq:sdp_guessing} is performed over an outer approximation of the quantum strategy set. Consequently,
\[
p_{\mathrm{guess}}^\star(w)\leq p_{\mathrm{guess},k}^{\mathrm{UB}}(w).
\]

Increasing the hierarchy level enlarges the operator-word set, with $\mathcal U_k\subset\mathcal U_{k+1}$, and introduces additional moment-matrix consistency conditions. Although the matrices at successive levels have different dimensions, their feasible sets become progressively more restrictive when projected onto the lower-level variables. The resulting guessing-probability upper bounds therefore form a monotonically nonincreasing sequence. For the standard NPA hierarchy, this sequence converges, under the usual assumptions, to the optimum in the associated commuting-operator model~\cite{navascues2008convergent}. The hierarchy thus provides a systematic way of improving the outer approximation by incorporating increasingly detailed information about the measurement algebra.

Additional physical assumptions can be incorporated through further constraints, although doing so may substantially increase the computational complexity. In dimension-bounded prepare-and-measure scenarios, specialized SDP relaxations can incorporate constraints associated with the finite dimension of the communicated system~\cite{navascues2015bounding,navascues2015characterizing}. Quantum networks present a different challenge: the independence of multiple sources imposes nonlinear constraints on the admissible quantum strategies that are not directly captured by the standard NPA moment-matrix conditions. Several extensions have been developed to address aspects of this problem. Scalar-extension relaxations introduce auxiliary scalar variables and additional consistency conditions to constrain the underlying quantum strategies~\cite{pozas2019bounding}, while the quantum inflation hierarchy exploits enlarged network configurations and compatibility relations to construct increasingly restrictive outer approximations~\cite{wolfe2021quantum}. In practice, incorporating these additional structures can make the resulting SDPs considerably more demanding and limit the hierarchy levels that can be reached.

Rather than solving the constrained optimization in Eq.~\eqref{eq:sdp_guessing} independently for every witness value $w$, we construct an upper-bound envelope using support functions, which can equivalently be understood through a Lagrangian relaxation. For a non-negative multiplier $\tau\geq0$, we define
\begin{equation}
F_k(\tau)
=
\max_{\Gamma\in\mathcal R_k}
\left\{G[\Gamma]+\tau W[\Gamma]\right\}.
\label{eq:support_function}
\end{equation}
Since Eve's measurement operators are included in the operator-word set $\mathcal U_k$, her guessing process is represented directly within the moment-matrix formulation, without requiring an explicit decomposition into guess-indexed state ensembles.

For any feasible moment matrix satisfying $W[\Gamma]\geq w$, and for any $\tau\geq0$, the following inequality holds:
\begin{equation}
G[\Gamma]
\leq G[\Gamma]+\tau\bigl(W[\Gamma]-w\bigr)
\leq F_k(\tau)-\tau w.
\end{equation}
Thus, every choice of $\tau$ provides an upper bound on the guessing probability at the prescribed witness value. By evaluating the support function on a finite grid $\mathcal T\subset\mathbb R_{\geq0}$, we obtain
\begin{equation}
p_{\mathrm{guess}}^\star(w)
\leq p_{\mathrm{guess},k}^{\mathrm{UB}}(w)
\leq
\min_{\tau\in\mathcal T}
\left\{F_k(\tau)-\tau w\right\}
\equiv \overline p_{\mathrm{guess}}(w).
\label{eq:dual_envelope}
\end{equation}

Geometrically, each multiplier $\tau$ defines an affine upper bound in the $(w,p_{\mathrm{guess}})$ plane, with slope $-\tau$. Taking the pointwise minimum of these affine functions produces a piecewise-linear, concave upper envelope of the guessing-probability trade-off. An important practical advantage is that, once the support-function SDPs have been solved for the selected grid, the envelope can be evaluated at arbitrary witness values without running additional optimizations. A denser multiplier grid generally provides a tighter envelope, while a coarse grid can leave substantial room for improvement.

For rigorous numerical bounds, the finite-precision support-function values must themselves be certified. In particular, each $F_k(\tau)$ can be replaced by a rigorously verified upper bound obtained from a dual-feasible solution of the corresponding SDP. Denoting this certified value by $\widehat F_k(\tau)\geq F_k(\tau)$, we obtain
\begin{equation}
p_{\mathrm{guess}}^\star(w)
\leq
\min_{\tau\in\mathcal T}
\left\{\widehat F_k(\tau)-\tau w\right\}
\equiv \overline p_{\mathrm{guess}}^{\mathrm{cert}}(w).
\label{eq:certified_dual_envelope}
\end{equation}
The corresponding certified lower bound on the conditional min-entropy is
\begin{equation}
H_{\min}^\star(w)
\geq
-\log_2\!\left[\min\left\{1,\overline p_{\mathrm{guess}}^{\mathrm{cert}}(w)\right\}\right].
\label{eq:sdp_min_entropy_bound}
\end{equation}
The distinction between the mathematical support function and its numerically certified upper estimate is important: the latter ensures that the reported envelope remains a valid upper bound despite finite numerical precision.

The superscript $\mathrm{cert}$ distinguishes the finite-precision certified envelope from $F_k(\tau)$; numerical results are reported together with the hierarchy level, multiplier grid, and dual-feasibility certification procedure.

\section{\revtitle{Variational Circuits and Numerical Protocol}}
\label{app:variational}

Variational quantum algorithms combine parameterized quantum circuits with classical optimization to minimize or maximize a prescribed objective~\cite{cerezo2021variational}. A circuit $U(\boldsymbol\theta)=U_L(\boldsymbol\theta_L)\cdots U_1(\boldsymbol\theta_1)$ is specified by a set of trainable parameters $\boldsymbol\theta$, which are updated iteratively using a classical optimizer. The choice of ansatz involves a trade-off between expressiveness and trainability: circuits that are too restrictive may fail to represent useful adversarial strategies, whereas generic deep circuits can exhibit barren plateaus, making their optimization difficult~\cite{holmes2022connecting,sim2019expressibility,mcclean2018barren,cerezo2021cost,larocca2025barren}. In our setting, the circuit architecture has an additional role: its connectivity explicitly encodes the physical assumptions of the scenario, including the network topology, source independence, and the information accessible to Eve. This allows us to construct variational models tailored to different adversarial capabilities, following the general idea of variational network simulation~\cite{doolittle2023variational}.

Let $S$ denote the collection of registers held by the honest parties and $E$ Eve's side-information register. The preparation circuit $U_{\mathrm P}(\boldsymbol\theta_P)$ acts on the initially uncorrelated state $|0\rangle_S|0\rangle_E$ and generates
\[
|\psi_{SE}(\boldsymbol\theta_P)\rangle
=
U_{\mathrm P}(\boldsymbol\theta_P)|0\rangle_S|0\rangle_E.
\]
This representation allows Eve's side information to be incorporated directly into the quantum state, rather than introduced through an explicit ensemble decomposition. For a publicly announced input string $\mathbf x$, the honest parties apply local, setting-dependent circuits $U_{\mathrm S}(\mathbf x,\boldsymbol\theta_M)$, while Eve applies $U_{\mathrm E}(\mathbf x,\boldsymbol\theta_E)$ to her available registers before producing a classical guess $e$. The input dependence of Eve's operations models her knowledge of the publicly announced generation settings. In network scenarios, independent sources are prepared by circuits acting on disjoint registers initialized in a product state, and each party's operations act only on the systems allowed by the corresponding causal structure. All measurements are implemented through computational-basis readout after the appropriate unitary transformations.

Collecting the circuit parameters into $\boldsymbol\theta=(\boldsymbol\theta_P,\boldsymbol\theta_M,\boldsymbol\theta_E)$, the resulting probabilities are
\begin{align}
p_{\boldsymbol\theta}(\mathbf a\vert\mathbf x)
  &=\sum_e p_{\boldsymbol\theta}(\mathbf a,e\vert\mathbf x),\\
p_{\mathrm{guess}}(\boldsymbol\theta)
  &=\sum_{\mathbf x}\pi(\mathbf x)\sum_{\mathbf a}
  p_{\boldsymbol\theta}(\mathbf a,e=\mathbf a\vert\mathbf x).
\end{align}
Here $\pi(\mathbf x)$ denotes the generation-setting distribution, and the notation $e=\mathbf a$ indicates that Eve's output is interpreted as a guess of the complete string of honest outcomes. Depending on the scenario, the observed behavior is constrained either through a scalar witness $W(\boldsymbol\theta)\equiv W[p_{\boldsymbol\theta}]$ or by requiring agreement with the full target distribution $p_{\mathrm{obs}}(\mathbf a\vert\mathbf x)$.

An important distinction from the SDP approach is that every parameter choice $\boldsymbol\theta$ specifies an explicit quantum strategy within the chosen ansatz. Consequently, once the observed-data constraints are satisfied, the corresponding guessing probability is achievable and provides a lower bound on the optimal guessing probability. The variational optimization therefore searches for explicit attacks, rather than directly approximating the global optimum over all quantum strategies.

For witness-based optimization, we consider a prescribed target value $W_t$ and minimize the penalized objective
\begin{equation}
\mathcal L_W(\boldsymbol\theta;W_t)
=-p_{\mathrm{guess}}(\boldsymbol\theta)
+\lambda_W\bigl(W_t-W(\boldsymbol\theta)\bigr)^2 ,
\label{eq:lagrangian_general}
\end{equation}
where $\lambda_W>0$ controls the strength of the constraint penalty. The squared term drives the circuit toward the target witness value, while the first term favors strategies that maximize Eve's guessing probability. Thus, this formulation targets a specified witness value rather than merely imposing a one-sided lower-bound constraint.

For full-behavior optimization, the corresponding objective is
\begin{equation}
\mathcal L_p(\boldsymbol\theta)
=-p_{\mathrm{guess}}(\boldsymbol\theta)
+\lambda_p\sum_{\mathbf x,\mathbf a}
\bigl[p_{\boldsymbol\theta}(\mathbf a\vert\mathbf x)
-p_{\mathrm{obs}}(\mathbf a\vert\mathbf x)\bigr]^2 ,
\label{eq:full_behavior_loss}
\end{equation}
where $\lambda_p>0$ controls the penalty associated with deviations from the target behavior. In this case, the optimization searches for an attack that maximizes Eve's guessing probability while reproducing the complete observed distribution.

In both cases, the penalty functions guide the numerical search but do not, by themselves, guarantee that a resulting circuit satisfies the required constraints. A low loss value is therefore not sufficient to establish an achievable lower bound. Each candidate circuit is accepted only after its witness value or full-behavior probabilities have been independently evaluated and the corresponding feasibility residuals have been verified to lie within the prescribed numerical tolerance. Only such feasible circuits are included in the reported guessing-probability lower bounds.

Numerical circuit evaluation and optimization are performed using the \texttt{PennyLane} framework~\cite{bergholm2018pennylane}, with parameter updates based on the Adam optimizer~\cite{kingma2014adam}. The circuit ansatz employs \texttt{StronglyEntanglingLayers}, which combines parameterized single-qubit rotations with entangling gates arranged according to a periodic connectivity pattern. The number of layers and the register connectivity determine the expressiveness of the circuit and are chosen according to the physical structure of each scenario. For witness-based calculations, the target value is scanned across the desired range of observed correlations. Full-behavior optimizations instead target the complete conditional probability distribution. In both cases, candidate solutions are retained only when the corresponding witness or full-behavior residuals satisfy the prescribed numerical feasibility tolerance. In our simulations, we got the highest $P_{guess}$ out of $n_{\mathrm{seeds}} = \text{31}$ different seeds of a circuit with depth set by $n_{\mathrm{layers}} = \text{4}$ variational layers. The Adam optimizer runs for $n_{\mathrm{epochs}} = \text{2500}$ iterations with an initial learning rate $l_{\mathrm{r}} = \text{0.05}$ that decays by a factor of $\gamma = \text{0.6}$ every $k = \text{400}$ epochs. The penalty parameter $\lambda$ is scheduled according to $\text{5}$ to $\text{2000}$, updating linearly every $\text{100}$ epochs to ensure precise convergence onto the target witness $W_t$. 

\end{document}